\documentclass[aps,prl,reprint,superscriptaddress]{revtex4-2}
\usepackage{graphicx}
\usepackage[T1]{fontenc}
\usepackage{xcolor}
\usepackage{hyperref}
\usepackage{amsmath}

\begin{document}


\title{Mott-Anderson localization in Ca$_{1-x}$Gd$_x$MnO$_3$}



\author{N.\ Novosel}
\affiliation{Institut za fiziku, Bijenička cesta 46, HR-10000 Zagreb,Croatia}
\author{T.\ Ivek}
\affiliation{Institut za fiziku, Bijenička cesta 46, HR-10000 Zagreb,Croatia}
\author{M.\ Rosić}
\affiliation{``Vinča'' Institute of Nuclear Sciences, National Institute of the Republic of Serbia, University of Belgrade, Mike Petrovića Alasa 12-14, 11351 Belgrade, Serbia}
\author{M.\ Čebela}
\affiliation{``Vinča'' Institute of Nuclear Sciences, National Institute of the Republic of Serbia, University of Belgrade, Mike Petrovića Alasa 12-14, 11351 Belgrade, Serbia}
\author{L.\ Brusač}
\affiliation{Institut za fiziku, Bijenička cesta 46, HR-10000 Zagreb,Croatia}
\author{M.\ Herak}
\affiliation{Institut za fiziku, Bijenička cesta 46, HR-10000 Zagreb,Croatia}
\author{Ž. Skoko}
\affiliation{Department of Physics, Faculty of Science, University of Zagreb, Bijenička cesta 32, HR-10000 Zagreb, Croatia}
\author{I. Kavre Piltaver}
\affiliation{University of Rijeka, Faculty of Physics and Center for Micro- and Nanosciences and Technologies, Radmile Matejcic 2, 51000 Rijeka, Croatia}
\author{M.\ Čulo}
\email{mculo@ifs.hr}
\affiliation{Institut za fiziku, Bijenička cesta 46, HR-10000 Zagreb,Croatia}


\date{\today}

\begin{abstract}
Modern quantum materials exhibit electric conduction determined by a complex interplay between interactions and disorder. Understanding charge transport and controlling and tuning phase transitions in these systems is challenging, yet essential for developing novel, low power, ultrafast electronics. Advanced theoretical modelling suggests that the band structure of these materials is influenced by the Mott-Anderson localization of conducting electrons, characterized by the opening of an energy gap with localized states at the Fermi level $E_\mathrm{F}$. Such an energy gap, however, has not been clearly demonstrated by electric transport measurements. Here we report a transport and magnetic study on the manganite Ca$_{1-x}$Gd$_x$MnO$_3$, which shows the presence of two conduction channels in the charge-ordered (CO) antiferromagnetic (AFM) phase, one with a mean-field-like activation and the other with spin-dependent hopping. We associate the former channel with the CO energy gap and the latter channel with the spin disorder-induced localized states at $E_\mathrm{F}$ related to a cluster spin-glass-like transition. These results provide, to date, the strongest experimental evidence in favor of the Mott-Anderson localization and offer new insights into the CO phase in manganites and possibly in other closely related materials.

\end{abstract}


\maketitle


At the very heart of modern condensed matter physics are materials in which conducting electrons strongly interact. These interactions often give rise to the localization of the conducting electrons at specific crystal sites, which results in the long-range ordered electronic structures. The most important examples are the closely related Mott insulating and charge-ordered (CO) phase. Such behavior has been found in many quantum materials of high technological interest, such as cuprates \cite{proust_remarkable_2019}, nickelates \cite{wang_experimental_2024}, manganites \cite{krichene_multifunctionality_2022}, transition-metal dichalcogenides \cite{wu_discovery_2023}, and organic conductors \cite{dressel_molecular_2020}.

Theoretical considerations imply that the hallmark of such interaction-induced (Mott) localization is the opening of an energy gap at the Fermi level $E_\mathrm{F}$ \cite{laad_mott_2024,seo_theoretical_2006}. However, dc resistivity --- one of the most ubiquitous experimental probes of the electric transport --- rarely exhibits the simple activated (Arrhenius) temperature ($T$) dependence that is expected for such a system. Moreover, the dc resistivity of many such materials follows some form of hopping transport \cite{tafra_charge_2024,catalan_metal-insulator_2000,ponnambalam_observation_1995}, which rather implies random disorder-induced (Anderson) localization with a finite density of localized states at $E_\mathrm{F}$ \cite{evers_anderson_2008}.

In recent years, some of us have suggested \cite{tafra_colossal_2025,tafra_charge_2024,ivek_semimetallic_2017} that such a discrepancy between the theory and the experiment can be resolved only within more advanced theories of Mott-Anderson localization, which study the electron localization in the presence of both interactions and disorder. According to these theories, the interactions open an energy gap at $E_\mathrm{F}$, while the disorder fills in the gap with localized states at $E_\mathrm{F}$ \cite{parzer_mapping_2025,marie_real-space_2022,di_sante_disorder-driven_2017,terletska_fingerprints_2011,dobrosavljevic_typical-medium_2010,aguiar_critical_2009,shinaoka_single-particle_2009,byczuk_mott-hubbard_2005,nakatsuji_mechanism_2004}. Such a band structure gives rise to two conduction channels: the thermal activation across the gap and the hopping among the localized states within the gap, governed by their respective activation energies. Accordingly, the conduction channel across the gap can be shorted out by the hopping channel, which explains why the dc resistivity measurements usually find fingerprints of the hopping transport only and fail to detect the Arrhenius behavior. 

In this Letter, we report a dc resistivity and magnetic study on manganites Ca$_{1-x}$Gd$_x$MnO$_3$ that, for the first time, clearly resolves both aforementioned conduction channels in the CO phase, one with a mean-field-like activation energy and the other with spin-dependent hopping transport. We interpret this behavior as evidence for an interaction-associated energy gap coexisting with localized states, with a spin-dependent contribution to hopping transport. We suggest that the main source of the spin disorder in Ca$_{1-x}$Gd$_x$MnO$_3$ lies in frozen, randomly oriented Mn core spins, revealed by the cluster spin-glass-like behavior. Our findings so far give one of the strongest pieces of evidence in favor of the Mott-Anderson localization in the CO phase. 

\begin{figure}
\includegraphics[scale=0.35]{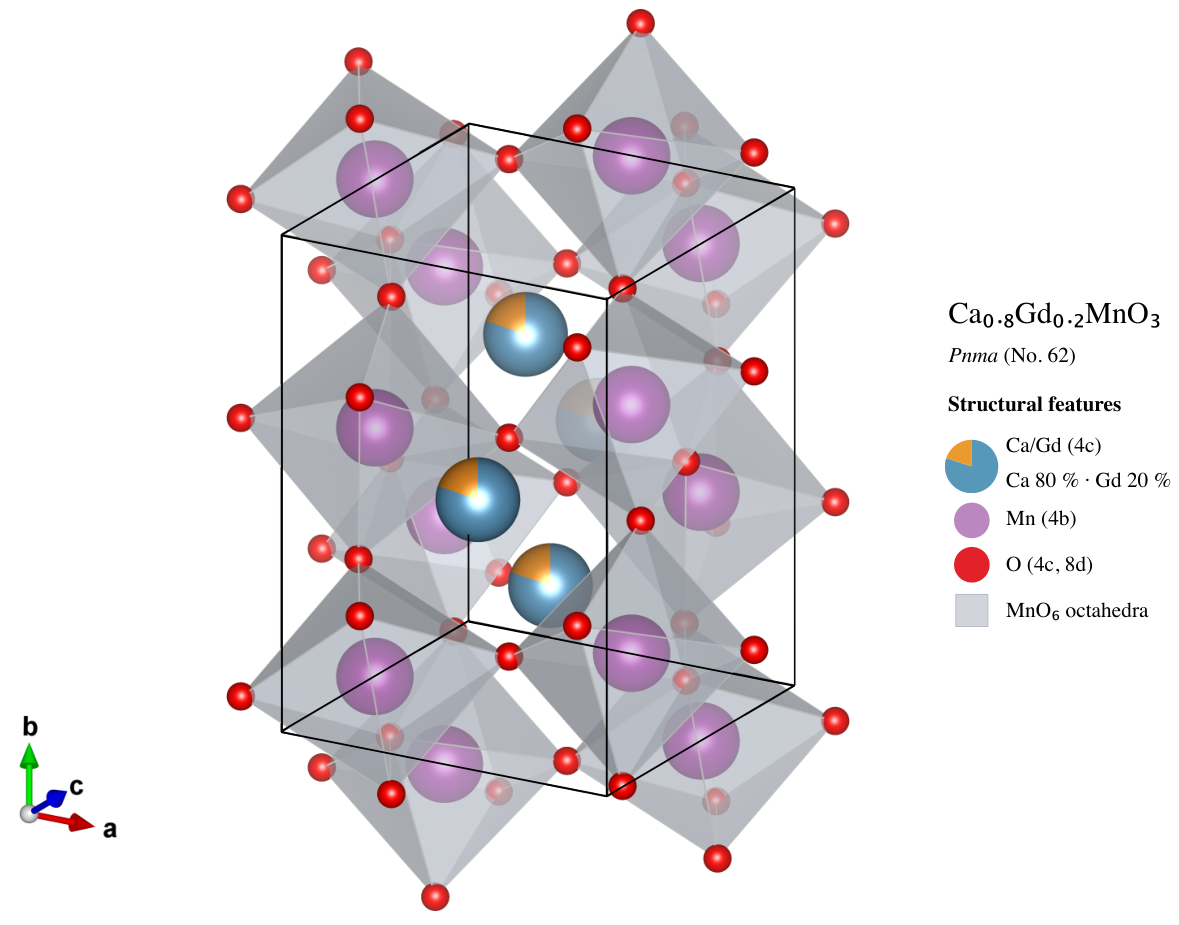}
\caption{Crystal structure of Ca$_{0.8}$Gd$_{0.20}$MnO$_3$ in the orthorhombic $P_{nma}$ space group (No.\ 62), showing the three-dimensional framework of corner-sharing MnO$_6$ octahedra. Ca and Gd share the same crystallographic A-site (Wyckoff position 4c) and are represented by two-coloured spheres corresponding to their nominal occupancies of 80\% and 20\%, respectively. Mn and O are shown in purple and red, respectively, and the unit-cell is indicated by black lines. The representation corresponds to the average crystal structure with no particular local ordering of Ca and Gd ions.} 
\label{fig:crystal_structure}
\end{figure}

The measurements were conducted on the sintered polycrystalline Ca$_{1-x}$Gd$_x$MnO$_3$ samples with $x = 0.05$, 0.10, 0.15, and 0.20, from the batch prepared in Ref.\ \cite{rosic_effects_2015}. Our powder X-ray diffractograms were analyzed with the help of crystal structures from Refs.\ \cite{wang_high_2009,geller_structure_1971,paszkowicz_lattice_2010} and show that the series contain a dominant orthorhombic $P_{nma}$ perovskite phase (Fig.\ \ref{fig:crystal_structure}) accompanied by only a small fraction of insulating, antiferromagnetic $\alpha$-Mn$_2$O$_3$ secondary phase in all four samples (see Supplemental Material \cite{supplement}). Energy-dispersive X-ray spectroscopy measurements show Ca/Gd ratios consistent with the intended substitution levels. Scanning electron microscopy gives mean grain sizes between approximately $0.8$ and $1.5~\mu$m across the series. These measurements characterize the sample morphology and indicate that the contribution of grain boundaries to the electrical resistance, if present, is minor. DC resistivity was measured within a Physical Property Measurement System in the $T$-range 2–300\,K and in magnetic fields ($H$) up to 160\,kOe. The field was always applied perpendicular to the current. 

\begin{figure}
\includegraphics[scale=0.45]{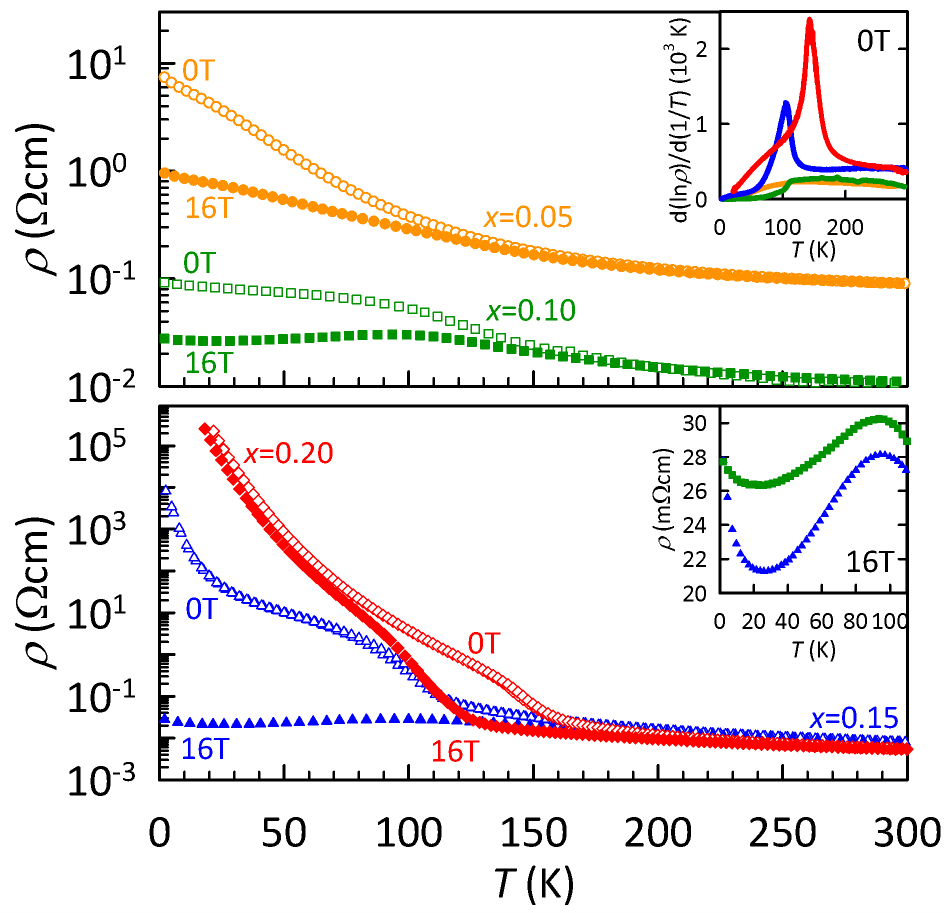}
\caption{DC resistivity vs. temperature for Ca$_{1-x}$Gd$_x$MnO$_3$ with $x = 0.05$ (orange circles), $x = 0.10$ (green squares), $x = 0.15$ (blue triangles), and $x = 0.20$ (red diamonds) in zero magnetic field (empty symbols) and in 16\,T (full symbols). The top inset shows the corresponding derivatives $\mathrm{d}\ln\rho/\mathrm{d}(1/T)$ in 0\,T. The bottom inset shows the enlarged low-$T$ part for $x = 0.10$ and $x = 0.15$ in 16\,T. The data for $x = 0.05$ and $x = 0.10$ are published elsewhere \cite{ivek_kondo-like_2025}. }
\label{fig:resistivity}
\end{figure}

The temperature dependence of dc resistivity $\rho(T)$ is shown in Fig.\ \ref{fig:resistivity}. As expected, the resistivity at room temperature decreases with Gd-doping due to an increasing number of Mn conducting ($e_g$) electrons \cite{DAGOTTO2001}. $\rho(T)$ for all $x$ increases with cooling and for $x = 0.15$ and 0.20 shows a phase transition at 100\,K and 150\,K, respectively, visible as a maximum in the derivative $\mathrm{d}\ln\rho/\mathrm{d}(1/T)$ (top inset), accompanied by a tiny thermal hysteresis. Such behavior is a clear fingerprint of a CO transition, which is well established both theoretically and experimentally in many related manganites \cite{DAGOTTO2001}. The width of the CO transition is rather broad ($2\delta T_\mathrm{CO}/T_\mathrm{CO} \approx 20$\,\%) (see Fig.\ S5), which implies that the CO phase develops only at short range possibly due to a non-negligible level of disorder in $x = 0.15$ and 0.20 \cite{vuletic_spin-ladder_2006}. Together with the thermal hysteresis in dc resistivity (Fig.\ \ref{fig:resistivity}) and magnetic ac susceptibility (Fig.\ \ref{fig:ac_susceptibility}), this points towards the formation of magnetic clusters, which will be discussed later. 


%

Fig.\ \ref{fig:resistivity} further shows that $\rho(T)$ significantly reduces with the applied field. This is typical for manganites and is commonly ascribed to the double exchange interaction that maximizes hopping of the conducting ($e_g$) electrons when the Mn core ($t_{2g}$) electrons are aligned \cite{DAGOTTO2001}. The largest impact occurs for $x = 0.15$, in which the field 16\,T completely destroys the CO insulating phase and induces the metal-like behavior. Similar metal-like behavior is also found for $x = 0.10$ in 16\,T (bottom inset). Interestingly, at low-$T$, $\rho(T)$ values in 16\,T for these two samples are very close, while their values in 0\,T diverge and differ by five orders of magnitude. The underlying cause of such behavior are percolations, which will be discussed later. In contrast to $x = 0.15$, the applied field has a small influence on $\rho(T)$ for $x = 0.20$, which is manifested mainly as a slight shift of the CO transition temperature. The low-$T$ resistivity upturn for $x=0.10$ and 0.15 in 16\,T (bottom inset of Fig.\ \ref{fig:resistivity}) may arise from Kondo-like scattering on Gd$^{3+}$ moments, as discussed for $x=0.05$ and 0.10 in Ref.\ \cite{ivek_kondo-like_2025}. This interpretation concerns the metal-like transport regime, distinct from the insulating regime of $x=0.20$ discussed below.       

In manganites, the CO phase implies the presence of antiferromagnetism, and the metallic phase implies the presence of ferromagnetism \cite{DAGOTTO2001}. Therefore, we performed magnetic characterization of the Ca$_{1-x}$Gd$_x$MnO$_3$ samples by measuring dc magnetization ($M$). $M$ was measured within a Magnetic Property Measurement System between 2 and 700\,K and in fields up to 7\,T. $M(T)$ was measured in the zero-field cooled (ZFC) and field-cooled (FC) protocols in $H = 100$\,Oe.  

\begin{figure}
\includegraphics[scale=0.45]{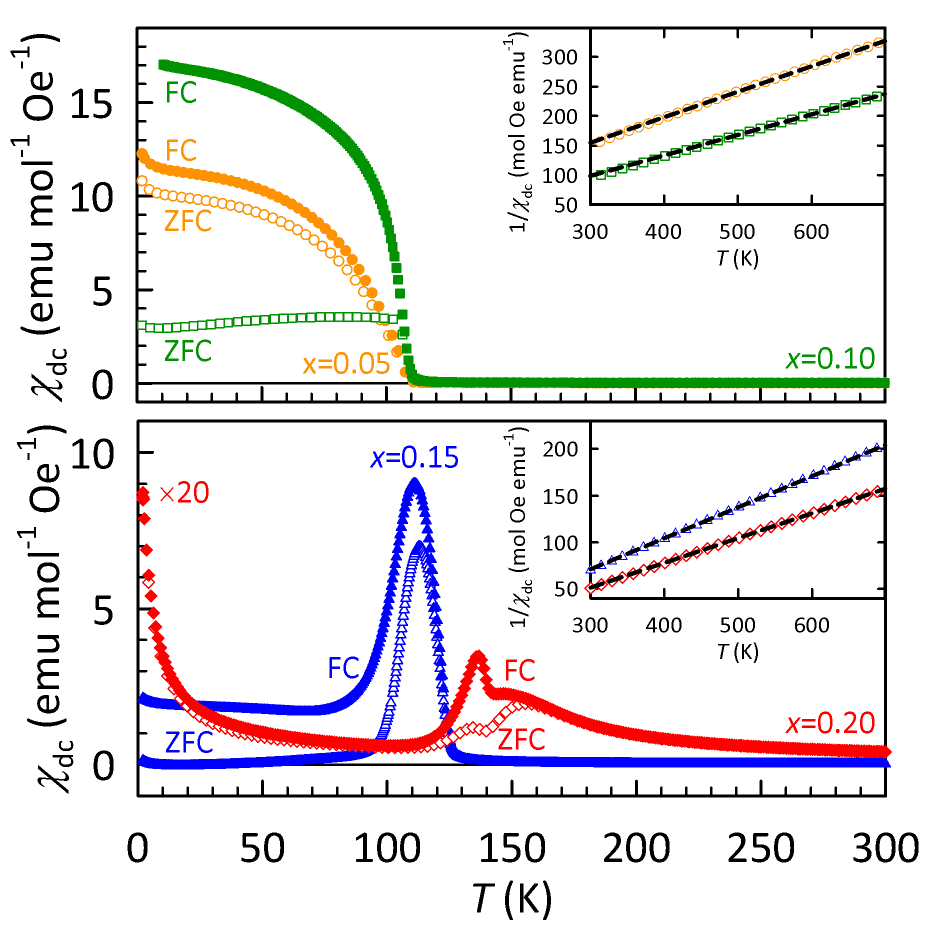}
\caption{Magnetic dc susceptibility $\chi_{\mathrm{dc}}$ vs. temperature for Ca$_{1-x}$Gd$_x$MnO$_3$ with $x = 0.05$ (orange circles), $x = 0.10$ (green squares), $x = 0.15$ (blue triangles), and $x = 0.20$ (red diamonds). Empty (full) symbols refer to ZFC (FC) curves. For convenience, data for $x = 0.20$ are multiplied by 20. Insets show $1/\chi_{\mathrm{dc}}$ vs. $T$ data above room temperature. Black dashed lines are Curie-Weiss fits. }
\label{fig:magnetization}
\end{figure}

The $T$-dependence of magnetic dc susceptibility $\chi_{\mathrm{dc}} = M/H$ is shown in Fig.\ \ref{fig:magnetization}. As we can see, $\chi_{\mathrm{dc}}(T)$ for all $x$ shows a phase transition between 110 and 140\,K. Two close maxima for $x = 0.20$ possibly indicate the presence of two phase transitions. Large values of $\chi_{\mathrm{dc}}$ and a separation between ZFC and FC curves imply that these transitions are ferromagnetic (FM). However, based on the behavior of the parent compound CaMnO$_3$, the conventional phase diagram of manganites, and the well-known phase separation phenomenon, we expect that the antiferromagnetic (AFM) order is realized at least in a part of the sample  \cite{DAGOTTO2001,briatico_double-exchange_1996}. Therefore, these transitions have to be studied in more detail. An upturn at low-$T$ can be ascribed to paramagnetic Gd dopands.   

$\chi_{\mathrm{dc}}$ at high-$T$ shows conventional paramagnetic behavior (insets of Fig.\ \ref{fig:magnetization}). It can be fitted to the Curie-Weiss law $\chi = C/(T-\mathrm{\Theta})$. As expected, the obtained Curie-Weiss temperature $\Theta$ increases with $x$ due to the increasing number of conducting ($e_g$) electrons that promote the double exchange. Note that at low-$T$, the system contains a mixture of phases, hence $\Theta$ cannot be used to identify a non-mean-field ground state of manganite samples. The effective magnetic moment extracted from $C$ is in excellent agreement with the value calculated from stoichiometry and literature data for the paramagnetic ions \cite{kittel_introduction_1996} (see Supplemental Material \cite{supplement}). 

%

\begin{figure}
\includegraphics[scale=0.45]{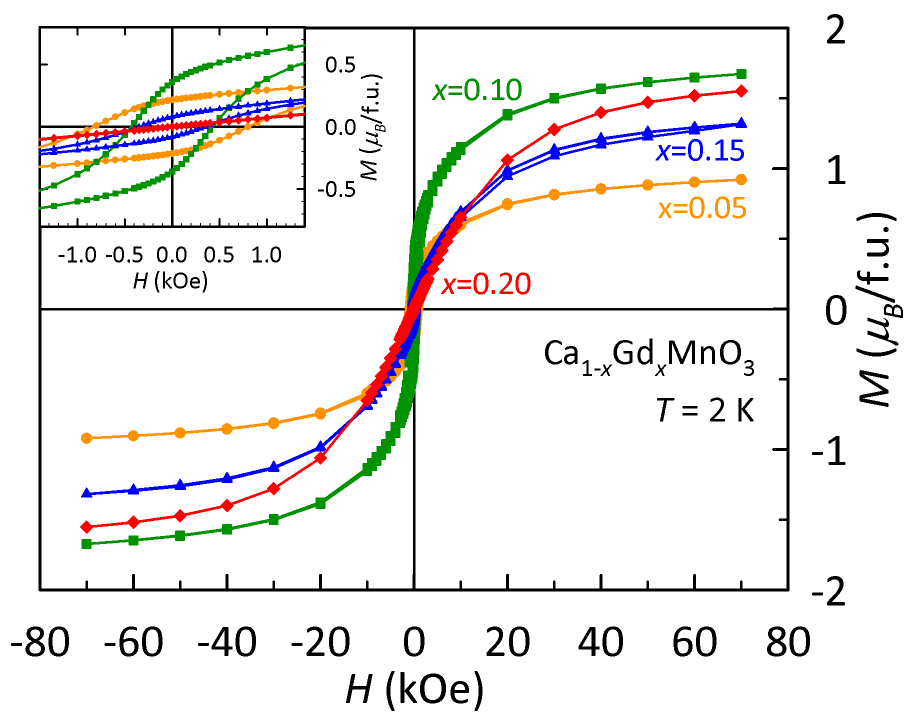}
\caption{DC magnetization vs. magnetic field at $T = 2$\,K for Ca$_{1-x}$Gd$_x$MnO$_3$ with $x = 0.05$ (orange circles), $x = 0.10$ (green squares), $x = 0.15$ (blue triangles), and $x = 0.20$ (red diamonds). $M$ is expressed in Bohr magnetons per formula unit ($\mu_B$/f.u.). Inset shows the region -1.5 -- 1.5\,kOe.}
\label{fig:hystereses}
\end{figure}

\begin{figure*}
\includegraphics[scale=0.36]{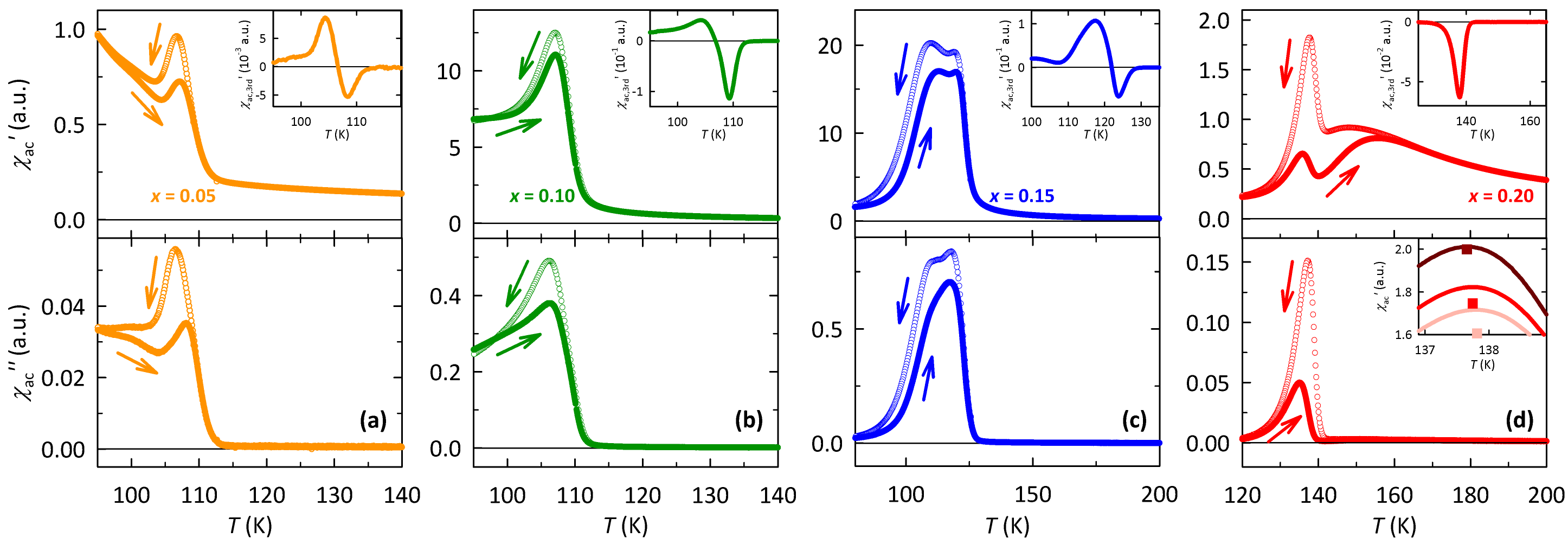}
\caption{Magnetic ac susceptibility $\chi_{\mathrm{ac}}$ (per mole) as a function of temperature for Ca$_{1-x}$Gd$_x$MnO$_3$ with \textbf{(a)} $x = 0.05$ (orange), \textbf{(b)} $x = 0.10$ (green), \textbf{(c)} $x = 0.15$ (blue), and \textbf{(d)} $x = 0.20$ (red). $\chi_{\mathrm{ac}}$ is measured at 231\,Hz and expressed in arbitrary units (a.u.) Top (bottom) panels refer to the real $\chi_{\mathrm{ac}}'$ (imaginary $\chi_{\mathrm{ac}}''$) part. Full (empty) symbols refer to warming (cooling). The third harmonic $\chi_{\mathrm{ac},3rd}'$ in cooling is shown in the top insets. Bottom inset of panel \textbf{(d)} shows the frequency dependence of $\chi_{\mathrm{ac}}'$ in cooling for $x = 0.20$, where the dark red, red, and light red lines refer to 28\,Hz, 231\,Hz, and 777\,Hz, respectively. }
\label{fig:ac_susceptibility}
\end{figure*}

DC magnetization vs. field is shown in Fig.\ \ref{fig:hystereses}. The $M$-$H$ curves for all $x$ have an S-shape, and for $x = 0.05$, 0.10, and 0.15, there is a clear hysteresis (inset). Although such curves resemble the FM behavior, they saturate at values that are much smaller than the full FM saturation expected from stoichiometry (Table S6). Following the widely accepted phase separation \cite{DAGOTTO2001}, we attribute this behavior to the coexisting FM and AFM clusters. Our estimate of the fraction of FM clusters ($f_\mathrm{FM}$) is 18.7, 31.3, 8.6, and 4.7\,\% for $x = 0.05$, 0.10, 0.15, and 0.20, respectively (see Supplemental Material \cite{supplement}).  

The mixture of the FM and AFM clusters highly complicates the identification of the phase transitions observed in Fig.\ \ref{fig:magnetization}. We therefore conducted detailed measurements of the magnetic ac susceptibility ($\chi_{\mathrm{ac}}$), which is one of the most powerful probes of the magnetic phase transitions. AC susceptibility was measured with an inductive high-resolution CryoBIND susceptometer between 4.2 and 320\,K with a small driving ac field (0.9\,Oe) with frequencies $f= 28$, 231, and 777\,Hz. The third harmonic was measured with the amplitude 7.2\,Oe. The component of Earth's magnetic field along the measurement axis was carefully compensated.
 
Magnetic ac susceptibility measurements are shown in Fig.\ \ref{fig:ac_susceptibility}. We can see that $\chi_{\mathrm{ac}}$ around 110\,K for $x = 0.05$, 0.10, and 0.15 in panels (a), (b), and (c), respectively, exhibits essential features of the FM transition \cite{balanda_ac_2013,topping_.c._2019}: a peak in the real part $\chi_{\mathrm{ac}}'$, non-zero imaginary part $\chi_{\mathrm{ac}}''$, and non-zero third harmonic $\chi_{\mathrm{ac},3rd}$, which on warming exhibits first a positive and then a negative maximum (insets). We associate this FM transition with the formation of FM clusters, the collective dynamics of which might also explain the thermal hysteresis of $\chi_{\mathrm{ac}}$ \cite{zhang_reversible_2023}. The double peak for $x = 0.15$ implies more complex behavior, which is left for a future study. 

The $x = 0.20$ sample behaves differently. Its $\chi_{\mathrm{ac}}$ around 160\,K in Fig.\ \ref{fig:ac_susceptibility}(d) exhibits essential features of the AFM transition \cite{balanda_ac_2013,topping_.c._2019}: a maximum in the real part $\chi_{\mathrm{ac}}'$, zero imaginary part $\chi_{\mathrm{ac}}''$, and zero third harmonic $\chi_{\mathrm{ac},3rd}$ (top inset). We associate this AFM transition with the formation of the AFM clusters, i.e., a short-range AFM order, which accounts for the broad, rounded maximum in $\chi_{\mathrm{ac}}'$ rather than a cusp‑like one, as well as for the thermal hysteresis \cite{zhang_reversible_2023}. This is the first case where ac susceptibility and its third harmonic provide an unambiguous AFM-like signature in a CO manganite, previously resolved mainly by neutron diffraction \cite{pissas_evolution_2023}. The AFM-like signature in $x = 0.05$, 0.10, and 0.15 cannot be seen since it is masked by the much stronger FM transition.  

The additional feature around 140\,K for $x = 0.20$ in Fig.\ \ref{fig:ac_susceptibility}(d) shows characteristics of the spin-glass transition \cite{topping_.c._2019,balanda_ac_2013}: a peak in the real part $\chi_{\mathrm{ac}}'$ that shifts to higher $T$ with increasing frequency (bottom inset), a corresponding peak in imaginary part $\chi_{\mathrm{ac}}''$, and a non-zero third harmonic $\chi_{\mathrm{ac},3rd}$ which on warming exhibits only a negative maximum (top inset). From the frequency dependence of the low-$T$ $\chi_{\mathrm{ac}}'$ peak for $x = 0.20$ we estimate a relative freezing-temperature shift $\Delta T_f/|T_f \Delta\mathrm{log}(2\pi f)| \approx 0.002$, which is much smaller than typical values for canonical spin glasses \cite{mydosh_spin_2014}. We associate this behavior with the collective freezing of tiny randomly oriented FM clusters, consistent with the small estimated FM fraction $f_{\mathrm{FM}}\approx4.7\%$ (Table S6). The measured frequency window corresponds to characteristic observation times $1/(2\pi f)\approx0.2$--$5.7$ ms, although the small frequency shift does not permit a reliable determination of the microscopic relaxation parameters.

Interestingly, the AFM transition in Ca$_{1-x}$Gd$_x$MnO$_3$ ($x = 0.20$) occurs at the same temperature as the CO transition [Figs.\ \ref{fig:resistivity} and \ref{fig:ac_susceptibility}(d)], which is in line with the most recent neutron diffraction study on the closely related La$_{1-x}$Ca$_x$MnO$_3$ \cite{pissas_evolution_2023}, but in disagreement with the conventional phase diagram of La$_{1-x}$Ca$_x$MnO$_3$ \cite{DAGOTTO2001}, where the CO and the AFM transitions occur at different temperatures. This correlation between the AFM and CO transition can be understood by noting that localization of the conducting ($e_g$) electrons hinders the FM double exchange, thus reinforcing the AFM superexchange interaction between the core ($t_{2g}$) electrons \cite{DAGOTTO2001}. 

\begin{figure}
\includegraphics[scale=0.45]{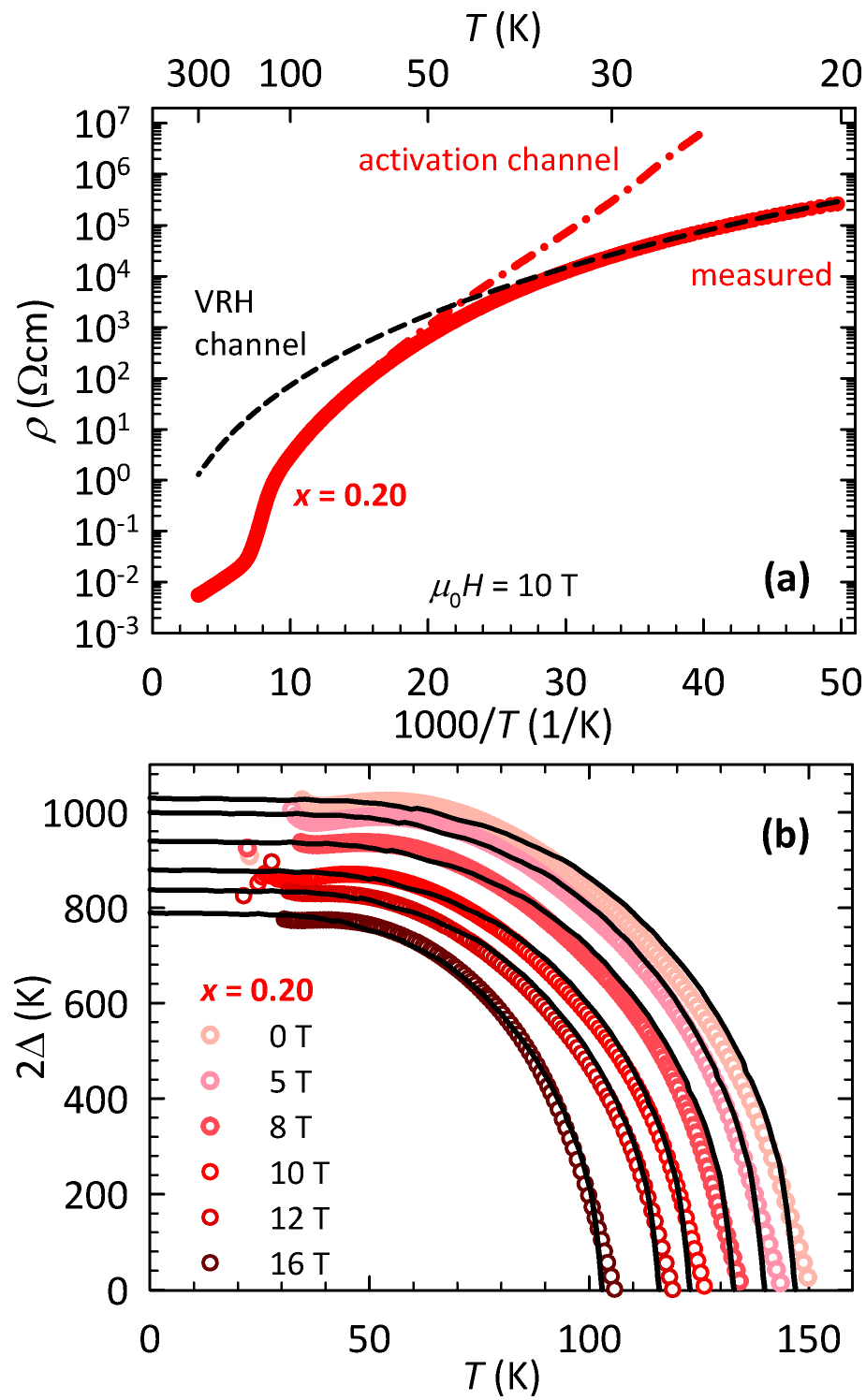}
\caption{\textbf{(a)} Decomposition of the measured resistivity for the Ca$_{1-x}$Gd$_x$MnO$_3$ sample $x = 0.20$ in 10\,T (full red symbols) into two conductivity channels (see text): the VRH channel (black dashed line) and the activation channel (red dash-dotted line). \textbf{(b)} The $T$-dependence of the activation energy extracted from the activation channel at various fields. Black lines are fits to $2\Delta(T) = 2\Delta(0)b(T/T_{\mathrm{CO}})$, where $b$ is the normalized numerical solution of the weak-coupling BCS gap equation \cite{Tinkham_book} (see Sec.\ VI of the Supplemental Material).}
\label{fig:BCS_analysis}
\end{figure}

Like in many related quantum materials, the dc resistivity of Ca$_{1-x}$Gd$_x$MnO$_3$ ($x =  0.20$) in the insulating CO/AFM phase does not follow the expected Arrhenius $T$-dependence [Fig.\ \ref{fig:BCS_analysis}a)] and thus shows no clear fingerprints of the gap at $E_\mathrm{F}$. This implies that the insulating behavior does not stem solely from the Mott localization, in contrast to the widely accepted theoretical considerations of the CO phase \cite{laad_mott_2024,phan_metallic_2016,seo_theoretical_2006,hotta_charge-orbital_2000}. Moreover, $\rho(T)$ data in $x = 0.20$ cannot be described by any single conventional insulating mechanism; simple activated transport, small-polaron hopping, or single-channel variable-range hopping (VRH) all fail to reproduce the low-$T$ curvature of $\rho(T)$ [Fig.\ \ref{fig:BCS_analysis}a)]. This implies that the insulating behavior does not stem solely from the Anderson localization either, as already pointed out in earlier work on a related manganite La$_{1-x}$Ca$_x$MnO$_3$ \cite{tafra_colossal_2025,novosel_grain-size-induced_2022}. 

Our detailed analysis shows that the $\rho(T)$ curve for $x = 0.20$ can be modelled only if we consider two conduction channels treated in parallel, specifically: (i) thermal activation across a $T$-dependent gap $2\Delta(T)$, $\rho_\mathrm{act}(T) = \rho_0 \exp(\Delta(T)/T)$ and (ii) three-dimensional VRH, $\rho_\mathrm{VRH}(T) \propto \exp(T_0/T)^{1/4}$ \cite{Mott_Book}, so that $1/\rho = 1/\rho_\mathrm{act} + 1/\rho_\mathrm{VRH}$ (see Supplemental Material \cite{supplement}). An example of such modelling is shown in Fig.\ \ref{fig:BCS_analysis}(a).   

The same analysis can be performed for $\rho(T)$ at all fields. As we can see in Fig.\ \ref{fig:BCS_analysis}(b) and Fig.\ S6, extracting $2\Delta(T)$ from the activation channel, rather than directly from the measured data, yields a clear mean-field-like $T$-dependence down to the lowest-$T$. $2\Delta(0)$ and $T_\mathrm{CO}$ both decrease with increasing field, keeping their ratio $2\Delta(0)/T_\mathrm{CO}$ practically constant, in accordance with the mean-field theory \cite{Tinkham_book} (see Table S7). The value $2\Delta(0)/T_\mathrm{CO} \approx 7$, however, is far from 3.5 expected from the conventional mean-field theory. Large ratios $2\Delta(0)/T_\mathrm{CO} \gg 3.5$ have also been reported in optical studies of CO manganites such as La$_{1-x}$Ca$_x$MnO$_3$, where $2\Delta(0)/T_\mathrm{CO}$ can reach $\approx 30$ \cite{kim_charge_2002}. This can be ascribed to the fluctuations of the order parameter, which, according to Kupčić \textit{et al.}\ \cite{kupcic_cdw_2014}, have little influence on $2\Delta(0)$, but substantially lower the critical temperature.  

The other conduction channel (VRH channel) is also found to depend on the applied field. Specifically, the VRH activation energy $T_0$ decreases with magnetic field (see Table S7), which is consistent with spin-dependent VRH \cite{zakhvalinskii_variable-range_2011,laiho_mechanisms_2005,wagner_spin_1998,viret_magnetic_1997}. This suggests the crucial role of spin disorder in electron localization, which may arise from the underlying structural disorder. 

The presence of these two conduction channels in Ca$_{1-x}$Gd$_x$MnO$_3$ ($x = 0.20$) clearly shows that, in contrast to the conventional Mott picture, the insulating behavior of the CO phase stems from the Mott-Anderson localization \cite{parzer_mapping_2025,marie_real-space_2022,di_sante_disorder-driven_2017,terletska_fingerprints_2011,dobrosavljevic_typical-medium_2010,aguiar_critical_2009,shinaoka_single-particle_2009,byczuk_mott-hubbard_2005}. We associate the spin-dependent VRH channel with hopping among localized states at $E_F$ in the presence of disordered Mn $t_{2g}$ core spins. Within the double-exchange picture, spatial variations in the relative orientations of these spins introduce disorder in the hopping amplitudes of the conducting $e_g$ electrons. This interpretation is supported by the cluster spin-glass-like behavior [Fig.\ \ref{fig:ac_susceptibility}(d)]  which implies the presence of randomly frozen FM clusters that are presumably smaller than the average hopping distance of $e_g$ electrons \cite{tafra_colossal_2025}. The spatial correlations of the spin disorder and the role of specific structural defects remain unresolved. Likewise, we associate the mean-field activation channel with the thermal excitation across the energy gap induced by CO/AFM interactions. The gap opens at the CO/AFM transition at $\approx 150$\,K [Figs.\ \ref{fig:BCS_analysis}(b), \ref{fig:resistivity}, and \ref{fig:ac_susceptibility}(d)], below which the CO/AFM clusters start to appear \cite{laad_mott_2024,phan_metallic_2016,seo_theoretical_2006,hotta_charge-orbital_2000}. A similar interplay between electron localization, double exchange, and competing magnetic orders has been reported in the mixed-valence ludwigite Fe$_3$O$_2$BO$_3$ \cite{larrea_j._magnetism_2004}. To our knowledge, this is the first demonstration where a CO gap in manganites is resolved from electric transport in the presence of localized states at $E_\mathrm{F}$. Until now, such behavior has been demonstrated only in the organic conductor $\alpha$-(BEDT-TTF)$_2$I$_3$ \cite{ivek_semimetallic_2017}.   

The Mott-Anderson localization scenario is further corroborated by our data for smaller Gd dopings: $x = 0.05$, 0.10, and 0.15. Namely, the samples with these dopings show fingerprints of the FM transition [Fig.\ \ref{fig:ac_susceptibility}(a), (b), and (c)] rather than a separately resolved cluster spin-glass-like anomaly. These samples also contain a larger fraction of FM clusters $f_{\mathrm{FM}}$ (Table S6), which are presumably large enough to exhibit metallic behavior and to accommodate FM domains. Indeed, we were not able to extract the mean-field activation and the spin-dependent VRH channels for $x = 0.05$, 0.10, and 0.15. Instead, we find percolation of metallic (FM) islands in the insulating (AFM) matrix, which is one of the key predictions of the Mott-Anderson localization theories \cite{parzer_mapping_2025,terletska_fingerprints_2011,shinaoka_single-particle_2009,byczuk_mott-hubbard_2005}. Specifically, $x=0.15$ is near the percolation threshold, as suggested by the field-driven crossover from insulator-like to metal-like behavior and the accompanying large resistivity reduction $\Delta\rho=\rho(0\,\mathrm{T})-\rho(16\,\mathrm{T})$ (Fig.\ \ref{fig:resistivity}). The $x=0.10$ and 0.05 samples are beyond the percolation threshold already in zero field \cite{ivek_kondo-like_2025}, whereas $x=0.20$ remains on the insulating side even in 16\,T. The exceptionally strong field response for $x=0.15$ can thus be understood in terms of its proximity to the percolation threshold.

In conclusion, our transport and magnetic study on the manganite Ca$_{1-x}$Gd$_x$MnO$_3$ for the first time clearly resolves the opening of a mean-field-like energy gap within the CO/AFM phase. The energy gap is found to be filled with disorder-induced localized states at $E_\mathrm{F}$ related to the cluster spin-glass-like behavior. Decreasing the Gd-doping results in an increase of the FM cluster size within the AFM background and in a percolative crossover from insulator-like to metal-like behavior. These results point strongly towards the Mott-Anderson localization of electrons. Future studies based on local probes such as magnetic atomic force microscopy, scanning tunneling microscopy, scanning near-field infrared nanoscopy, and angle-resolved photoemission spectroscopy are indispensable for the development of a theoretical model of electric conduction and a full understanding of these strongly correlated systems with disorder and percolation. 



\begin{acknowledgments}
This research was funded by the project \textit{Ground States in Competition - Strong Correlations, Frustration, and Disorder} (FrustKor) financed by the Croatian Government and the European Union through the National Recovery and Resilience Plan 2021–2026 (NPOO), by the Cryogenic Centre at the Institute of Physics—KaCIF co-financed by the Croatian Government and the European Union through the European Regional Development Fund-Competitiveness and Cohesion Operational Programme (Grant No. KK.01.1.1.02.0012), and by the Ministry of Science, Technological Development and Innovation of the Republic of Serbia, based on Contract no. 451-03-33/2026-03/200017 through the realization of research theme 1702614 (``Vinča'' Institute of Nuclear Sciences—National Institute of the Republic of Serbia, University of Belgrade). The authors also acknowledge support from the European Union NextGenerationEU project (NPOO.C3.2.R2-I1.06.0083), under which the SEM and EDS analyses were conducted. We thank Silvia Tomić, Damir Dominko, Ivan Balog, and {\DJ}uro Drobac for fruitful discussions and technical support.
\end{acknowledgments}

\bibliography{references}

\clearpage
\onecolumngrid

\begin{center}
  \textbf{\large Supplemental Material: Mott-Anderson localization in Ca$_{1-x}$Gd$_x$MnO$_3$}
\end{center}

\setcounter{equation}{0}
\setcounter{figure}{0}
\setcounter{table}{0}
\setcounter{page}{1}
\makeatletter

\renewcommand{\thetable}{S\arabic{table}}
\renewcommand{\thefigure}{S\arabic{figure}}
\renewcommand{\theequation}{S\arabic{equation}}

\section{Crystal structure}

The magnetotransport and magnetic study reported in the main text was conducted on the sintered polycrystalline Ca$_{1-x}$Gd$_x$MnO$_3$ samples with $x = 0.05$, 0.10, 0.15, and 0.20, from the batch of samples prepared in Ref.\ \cite{rosic_effects_2015}. In order to determine the crystal structure and phase composition of our samples, we have performed a detailed powder X-ray diffraction (PXRD) measurements including the Rietveld refinement. As we will see, our results of the PXRD analysis are consistent with those reported earlier on other samples from the same batch \cite{rosic_effects_2015} . 

\subsection{Powder X-ray diffraction data collection}

PXRD patterns of the Ca$_{1-x}$Gd$_x$MnO$_3$ series ($x = 0.05$, 0.10, 0.15, and 0.20) were collected at room temperature on a Bruker D8 Discover diffractometer operated in Bragg-Brentano para-focusing geometry in a coupled $2\theta/\theta$ scan mode. Cu K$_\alpha$ radiation from a line-focus sealed tube was employed [$\lambda$(K$_{\alpha1}) = 1.54060$\,\AA, $\lambda$(K$_{\alpha2}) = 1.54439$\,\AA]. K$_\beta$ radiation was suppressed by a Ni low-$\beta$ filter.

A primary Soller slit of $2.5^\circ$ and a fixed 0.4\,mm ($0.23^\circ$) divergence slit were used. An 18\,mm anti-scatter slit was mounted on the diffracted-beam side, and a rotary absorber was used to extend the linear response range of the detector. Diffracted intensities were recorded using a LynxEye XE-T silicon strip detector in one-dimensional scanning mode with an angular opening of $1.993^\circ$ $2\theta$ and a detector slit opening of 6.5\,mm.

Measurements were performed on sintered specimens in the form of rectangular parallelepipeds of cca. $6 \times 2$\,mm$^2$ surface area, the (sintered and polished) face being presented to the beam and the 5\,mm edge oriented within the diffraction plane. Each specimen was mounted on a flat holder with its diffracting surface brought onto the focusing circle by means of the $z$ drive, and was kept stationary during data collection, rotation being precluded by the specimen geometry. Each pattern was recorded over the range $25-85^\circ$ $2\theta$ with a step size of $0.010^\circ$ in continuous PSD-fast mode, comprising 6195 detector steps at 6.00\,s per step and yielding 6001 integrated data points at an effective counting time of 1152\,s per point; the total acquisition time amounted to 10\,h 40\,min per specimen.

\subsection{Rietveld refinement}

Rietveld refinements were performed with HighScore Plus, version 3.0.0 (Malvern PANalytical). The structural model of the orthorhombic perovskite phase was taken from the Inorganic Crystal Structure Database, entry ICSD-164750 (ICSD release [2015.1]) - Ca$_{0.9}$Gd$_{0.1}$MnO$_3$, space group $P_{nma}$ (No.\ 62), $a = 5.2989(3)$\,\AA, $b = 7.4818(2)$\,\AA, $c = 5.2833(7)$\,\AA, $V = 209.46$\,\AA$^3$, $Z = 4$ - as determined by Wang \textit{et al.}\ \cite{wang_high_2009}. Within this model the A site (Wyckoff position $4c$) is jointly occupied by Ca and Gd; for each specimen the Gd site-occupancy factor was fixed at the nominal composition and the sum of the Ca and Gd occupancies was constrained to unity, so that no compositional parameter was refined against the diffraction data. Fractional atomic coordinates and isotropic displacement parameters were likewise kept fixed at the values of the reference structure, namely Ca/Gd $4c$ (0.0335, 1/4, -0.0082), Mn $4b$ (1/2, 0, 0), O1 $4c$ (0.4888, 1/4, 0.0682) and O2 $8d$ (0.2889, 0.0300, -0.2870), with $B_{iso} = 0.82(3)$, 0.30(2), 1.06(4), and $1.38(8) \times 10^4$\,pm$^2$, respectively, since neither the Bragg-to-background ratio nor the crystallite statistics of a stationary specimen support their independent determination. The model corresponds to a GdFeO$_3$-type tilted perovskite with Mn-O distances of 1.898-1.913\,\AA\ and nine A-O contacts between 2.34 and 2.91\,\AA.

A secondary bixbyite-type $\alpha$-Mn$_2$O$_3$ phase was included in all refinements, its structural model being taken from ICSD-9090 - space group $P_{bca}$ (No.\ 61; reported in the $P_{cab}$ setting), $a = 9.4157(3)$\,\AA, $b = 9.4233(3)$\,\AA, $c = 9.4047(3)$\,\AA, $V = 834.45$\,\AA$^3$, $Z = 16$ - as determined by Geller\ \cite{geller_structure_1971}.

The background was determined prior to refinement by means of the automatic algorithm implemented in HighScore Plus, with automatic curvature and threshold selection and an additional $1/x$ term accounting for the low-angle rise, and was subsequently held fixed. Peak shapes were modelled with a pseudo-Voigt function. The refined parameters comprised the scale factors of both phases, the specimen-height correction, the lattice parameters, and the specimen-dependent Caglioti width coefficients; the zero shift was held at zero throughout, and between 10 and 12 parameters were refined per pattern. The refined specimen heights ranged from $-0.040(4)$ to $+0.301(5)$\,mm, consistent with the thickness tolerance of the individual sintered blocks.

Convergence was assessed from the conventional agreement factors, with $R_{wp}$ in the range $2.03-2.46$\,\%, $R_{exp}$ in the range $1.81-2.06$\,\% and a goodness of fit between 1.17 and 1.42. It should be noted, however, that the low $R_{wp}$ values reflect to a considerable extent the dominance of the fitted background.

\subsection{Phase composition}

\begin{figure}
\centering
\includegraphics[scale=0.95]{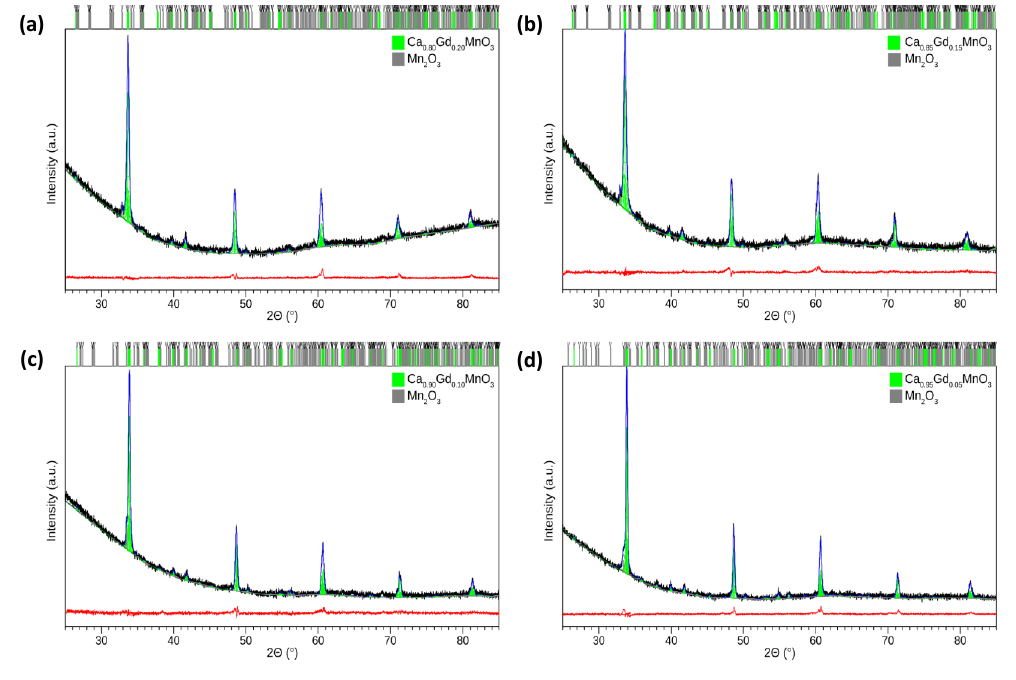}
\caption{Rietveld refinement of the X-ray diffraction patterns of Ca$_{1-x}$Gd$_x$MnO$_3$ for \textbf{(a)} $x = 0.20$, \textbf{(b)} $x = 0.15$, \textbf{(c)} $x = 0.10$, and \textbf{(d)} $x = 0.05$. Black line denotes the observed intensities and the blue line the calculated profile; green shading marks the contribution of the perovskite phase. The red curve at the bottom of each panel is the difference between the observed and calculated profiles, shifted downwards for clarity. The tick rows above each panel give the calculated reflection positions of the perovskite (green) and of $\alpha$-Mn$_2$O$_3$ (grey).}
\label{fig:supplement_XRD_scans}
\end{figure}

The observed, calculated and difference diffraction profiles obtained from the Rietveld refinements are shown in Fig.\ \ref{fig:supplement_XRD_scans}, panels (a)-(d) corresponding to $x = 0.20$, 0.15, 0.10, and 0.05, respectively. The obtained diffraction profiles are almost identical to the ones previously reported on other samples from the same batch \cite{rosic_effects_2015}, implying that all samples within the same batch are almost the same. All four patterns are indexed on the orthorhombic GdFeO$_3$-type perovskite structure, space group $P_{nma}$ (No.\ 62), with no reflections attributable to a lower-symmetry variant or to a coexisting perovskite polymorph. Notably, no splitting or shouldering beyond that expected from the $P_{nma}$ multiplets is observed at any composition, which indicates that the series remains single-phase with respect to the perovskite across the investigated range $0.05 \leq x \leq 0.20$ and that Gd is incorporated into the A sublattice rather than segregating into a separate gadolinium-bearing phase. 

A minor secondary phase of bixbyite-type $\alpha$-Mn$_2$O$_3$ ($P_{bca}$, No.\ 61) accompanies the perovskite in every specimen; in Fig.\ \ref{fig:supplement_XRD_scans} its calculated reflection positions are marked in grey in the tick row above each panel, those of the perovskite in green. The minor $\alpha$-Mn$_2$O$_3$ phase, being antiferromagnetic, insulating, and only present with a very small fraction, likely does not influence our magnetotransport and magnetic measurements in any significant way. 

\subsection{Composition dependence of the unit-cell parameters}

\begin{figure}
\centering
\includegraphics[scale=0.95]{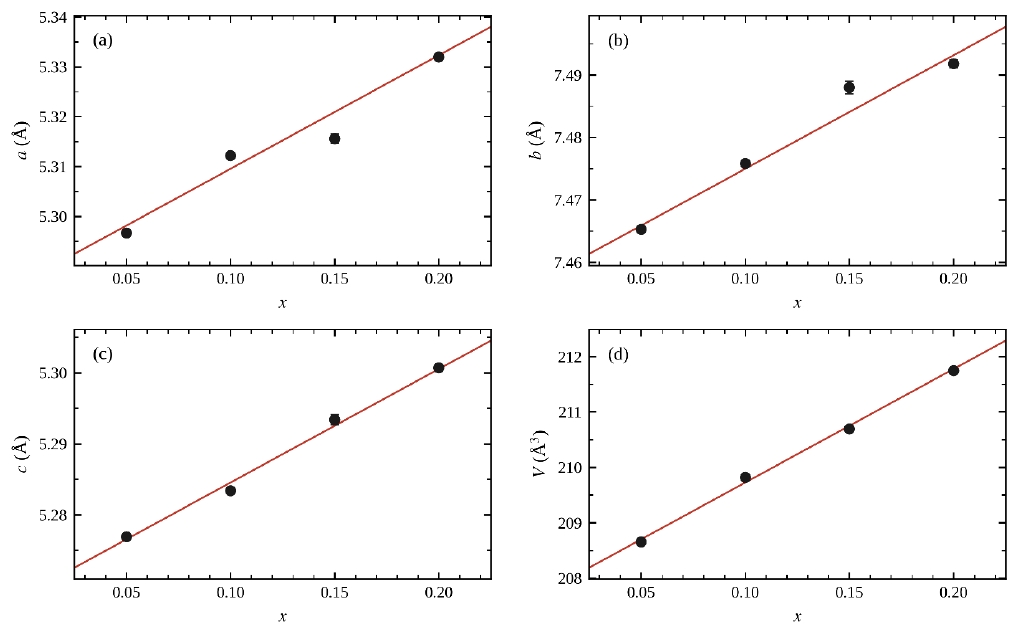}
\caption{Composition dependence of the unit-cell parameters of Ca$_{1-x}$Gd$_x$MnO$_3$: \textbf{(a)} $a$, \textbf{(b)} $b$, \textbf{(c)} $c$, and \textbf{(d)} unit-cell volume $V$. Solid lines are weighted linear fits. Error bars represent the standard uncertainties of the Rietveld refinement and are in most cases smaller than the symbols.}
\label{fig:supplement_lattice_parameters}
\end{figure}

The refined lattice parameters and the unit-cell volume are shown in Table \ref{tab:lattice_parameters} and are displayed as a function of the gadolinium content in Fig.\ \ref{fig:supplement_lattice_parameters}, panels (a)-(d) showing $a$, $b$, $c$, and $V$, respectively, together with the weighted linear fits discussed below. The obtained lattice parameters are very similar to the ones previously reported on other samples from the same batch \cite{rosic_effects_2015}. All three orthorhombic axes increase monotonically with the gadolinium content, from $a = 5.2967(4)$\,\AA, $b = 7.4653(4)$\,\AA, and $c = 5.2769(3)$\,\AA\ at $x = 0.05$ to $a = 5.3320(5)$\,\AA, $b = 7.4918(6)$\,\AA, and $c = 5.3007(4)$\,\AA\ at $x = 0.20$, the unit-cell volume increasing correspondingly from 208.656(23) to 211.743(31) \AA$^3$.

\begin{table}
\centering
\setlength{\tabcolsep}{20pt}
\begin{tabular}{|l|cccc|}
\hline
 & $x = 0.05$ & $x = 0.10$ & $x = 0.15$ & $x = 0.20$ \\ \hline
$a$ (\AA) & 5.2967(4) & 5.3122(4) & 5.3156(9) & 5.3320(5) \\
$b$ (\AA) & 7.4653(4) & 7.4758(5) & 7.4880(10) & 7.4918(6) \\
$c$ (\AA) & 5.2769(3) & 5.2834(4) & 5.2934(7) & 5.3007(4) \\
$V$ (\AA$^3$) & 208.656(23) & 209.819(26) & 210.694(53) & 211.743(31) \\ 
$a/\sqrt{2}$ (\AA) & 3.7454 & 3.7563 & 3.7587 & 3.7703 \\ 
$b/2$ (\AA) & 3.7327 & 3.7379 & 3.7440 & 3.7459 \\ 
$c/\sqrt{2}$ (\AA) & 3.7313 & 3.7359 & 3.7430 & 3.7482 \\ 
\hline
\end{tabular}
\caption{Structural parameters of Ca$_{1-x}$Gd$_x$MnO$_3$ obtained by Rietveld refinement (space group $P_{nma}$, No.\ 62). Standard uncertainties in the last digit are given in parentheses. 
\label{tab:lattice_parameters}}
\end{table}

Weighted linear regression yields:
\begin{align}
a(x) = [5.2867(5) + 0.2278(42) \cdot x]\ \text{\AA}\ (R^2 = 0.940),\\
b(x) = [7.4568(5) + 0.1819(47) \cdot x]\ \text{\AA}\ (R^2 = 0.958),\\
c(x) = [5.2685(4) + 0.1599(33) \cdot x]\ \text{\AA}\ (R^2 = 0.993),\\
V(x) = [207.675(30) + 20.49(25) \cdot x]\ \text{\AA}^3 (R^2 = 0.997),
\end{align}
so that the series follows Vegard's law to within the precision of the measurement. Furthermore, the extrapolation of the volume to $x \to 0$ gives 207.68(3)\,\AA$^3$, which differs by only 0.10\,\% from the 207.47\,\AA$^3$ obtained from the accurate lattice parameters reported for stoichiometric CaMnO$_3$ at 302 K by Paszkowicz \textit{et al.}\ \cite{paszkowicz_lattice_2010}, while the value interpolated at $x = 0.10$, 209.72\,\AA$^3$, differs by 0.12\,\% from the 209.46\,\AA$^3$ of the reference structure ICSD-164750 \cite{wang_high_2009} used as the starting model. The internal consistency of the regression is further supported by the relative expansion rates, which amount to 4.31, 2.44, and 3.04\,\% per unit $x$ for $a$, $b$, and $c$, and whose sum, 9.78\,\%, reproduces the corresponding rate for the volume, 9.87\,\%, as required for a small dilatation.

Notably, the observed volume expansion runs counter to the naive expectation based on the A-site radii alone. According to the Shannon radii, the substitution of Ca$^{2+}$ ($r_{VIII} = 1.12$\,\AA) by Gd$^{3+}$ ($r_{VIII} = 1.053$\,\AA) reduces the mean A-cation radius by 0.067\,\AA\ per unit $x$ and would, taken in isolation, contract the lattice. In contrast, charge compensation requires the concomitant reduction of Mn$^{4+}$ ($r_{VI} = 0.530$\,\AA) to high-spin Mn$^{3+}$ ($r_{VI} = 0.645$\,\AA), which enlarges the mean B-cation radius by 0.115\,\AA\ per unit $x$. Since the corner-sharing MnO$_6$ octahedra constitute the framework of the perovskite while the A cation merely fills the resulting cuboctahedral cavity, the B-site term prevails and the lattice expands. It is essential to emphasize that this behaviour is diagnostic of successful aliovalent doping: were the Gd$^{3+}$ not electronically compensated on the Mn sublattice, a lattice contraction would be expected instead.

Building on these insights, the magnitude of the expansion can be assessed quantitatively. Assuming a constant octahedral tilt angle, $V \propto d(\mathrm{Mn-O})^3$, which with $d(\mathrm{Mn-O}) \approx 1.90$\,\AA\ predicts d$V$/d$x$ $\approx$ 37\,\AA$^3$. The observed slope of 20.49(25)\,\AA$^3$ amounts to 55\,\% of this value, the deficit being consistent with the enhanced GdFeO$_3$-type octahedral tilting driven by the simultaneous contraction of the A site, that is, by the decrease of the Goldschmidt tolerance factor. The two substitutional effects therefore act in opposition and only partially cancel, the B-site expansion prevailing.

\subsection{Line broadening}

The diffraction lines broaden systematically with increasing gadolinium content, as is already apparent from a comparison of the profiles in Fig.\ \ref{fig:supplement_XRD_scans}. The refined specimen contribution to the line width, expressed as an effective full width at half maximum, increases monotonically from $0.19^\circ$ at $x = 0.05$ to $0.25^\circ$ at $x = 0.10$ and $0.32^\circ$ at both $x = 0.15$ and $x = 0.20$, against an instrumental width of approximately $0.11-0.13^\circ$ over the measured angular range. The specimen contribution is therefore dominant in every case and grows by a factor of about 1.7 across the series.

The present data do not permit this broadening to be resolved into its physical components. Attempts to refine the tan$^2 \theta$ term of the Caglioti function, which would carry the microstrain contribution, did not converge for three of the four specimens: over the accessible range of $25-85^\circ$ $2\theta$ the factor tan$^2 \theta$ varies only between 0.05 and 0.85, so that $U$ and $W$ remain strongly correlated, and the reflections above $60^\circ$ $2\theta$ carry too little intensity above the fluorescence background to constrain the high-angle behaviour. Furthermore, the unresolved orthorhombic multiplets contribute a broadening whose angular dependence is likewise proportional to tan$\theta$ and which is consequently indistinguishable from a microstrain term. A Williamson-Hall analysis was therefore not attempted.

The observed trend is accordingly reported as an empirical increase of the specimen broadening with doping level. It appears consistent with a progressive increase of compositional inhomogeneity across the A sublattice, to which the growing orthorhombic distortion of the unresolved multiplets also contributes, but a quantitative separation of crystallite size and microstrain would require data of substantially higher angular range and counting statistics.

\section{Surface morphology and elemental composition}

In order to determine the surface morphology and elemental composition of our samples, we have performed detailed scanning electron microscopy (SEM) and energy-dispersive X-ray spectroscopy (EDS) measurements. As we will see, our results of the SEM and EDS analysis are consistent with those reported earlier on other samples from the same batch \cite{rosic_effects_2015}.

\subsection{Scanning electron microscopy and energy-dispersive X-ray spectroscopy}

Surface morphology and elemental composition of the samples were investigated using a Jeol JSM-7800F field-emission scanning electron microscope (FE-SEM) equipped with an EDS system. Surface morphology was examined using secondary electron (SE) imaging at an accelerating voltage of 15\,kV and a working distance (WD) of 10\,mm. Grain size analysis was performed from the acquired SEM images, with 100 grains analyzed for each sample. The grain size distributions were determined by grouping the measured grains into size intervals of 0-1, 1-2, 2-3, 3-4, and 4-5\,$\mu$m, and the mean grain size and corresponding standard deviation were calculated for each sample.

Elemental composition was determined by EDS using an Oxford Instruments X-Max 80\,mm$^2$ EDS detector. EDS measurements were performed at an accelerating voltage of 15\,kV and a working distance of 10\,mm. For each sample, EDS analysis was performed at ten different locations, and the reported elemental concentrations represent the mean values of the ten measurements, with the corresponding standard deviations indicating the variation among the measurements. The elemental concentrations were obtained in wt.\% and, where required, converted to at.\% for comparison with previously reported compositions. The Gd substitution parameter, $x$, was calculated from the measured Ca and Gd concentrations by converting their respective weight fractions into relative amounts of substance using their atomic masses.

\subsection{SEM analysis}

\begin{figure}
\centering
\includegraphics[scale=0.9]{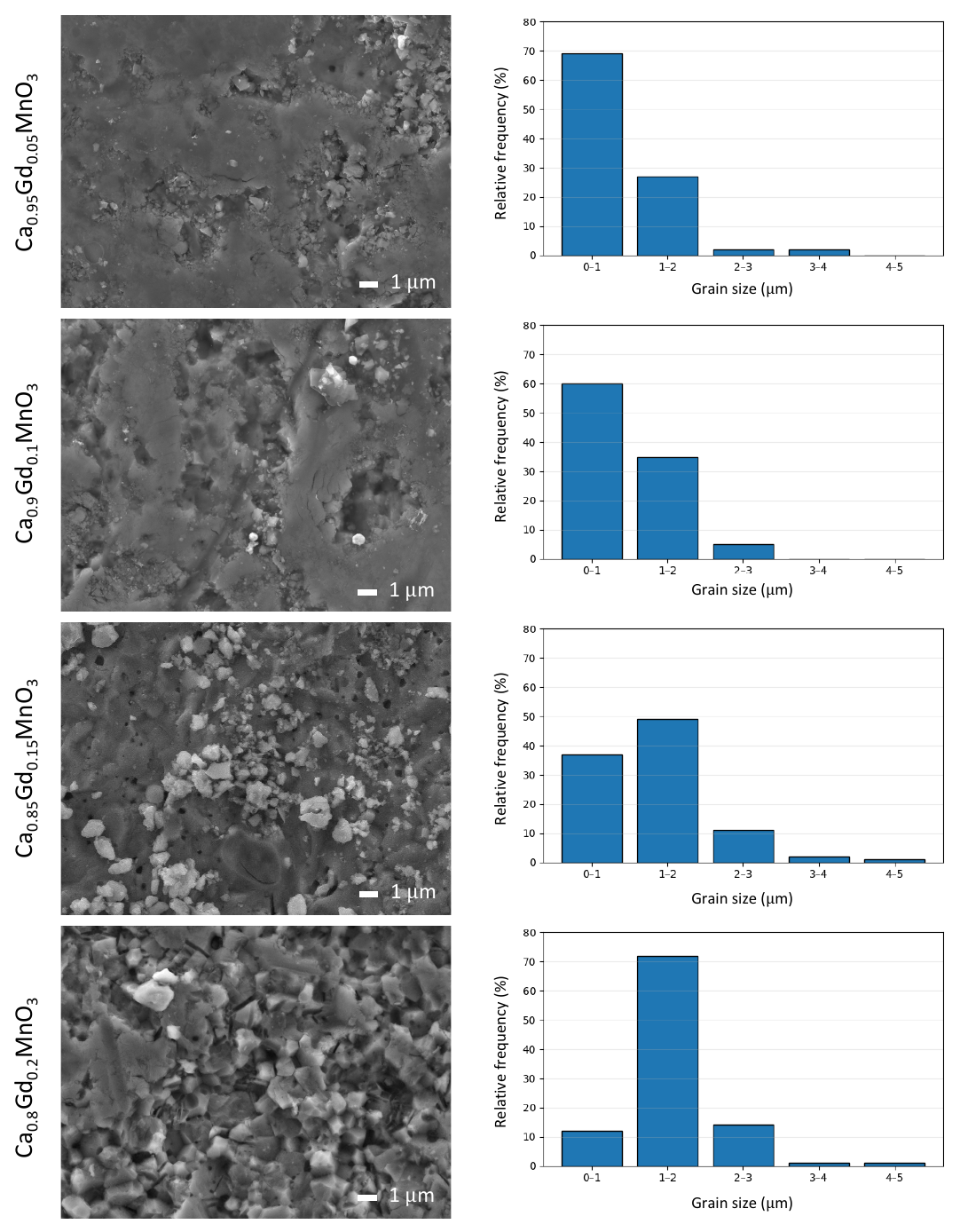}
\caption{SEM micrographs of Ca$_{1-x}$Gd$_x$MnO$_3$ ($x = 0.05$, 0.1, 0.15, and 0.2) and grain size distribution.}
\label{fig:supplement_grain_size}
\end{figure}

Grain size analysis was performed using SEM images, with 100 grains analyzed for each sample. The resulting grain size distributions are presented in the corresponding histograms shown in Fig.\ \ref{fig:supplement_grain_size}. As can be clearly seen, all samples contain large grains of around $1~\mu\mathrm{m}$, implying small surface to volume ratio, i.e., negligible grain boundary effects on the magnetotransport and magnetic data presented in the main text. A clear and systematic trend is observed, consistent with the behavior previously reported for different samples from the same batch \cite{rosic_effects_2015}: the grain size increases with increasing Gd content.

For the Gd5\% sample, 69\,\% of the analyzed grains are in the 0–1\,$\mu$m size range. This fraction progressively decreases with increasing Gd content, reaching 60\,\% for Gd10\%, 37\,\% for Gd15\%, and only 12\,\% for Gd20\%. In the Gd20\% sample, the majority of grains (72\,\%) are instead in the 1–2 $\mu$m size range.

The calculated mean grain sizes further support this trend, increasing from $0.8 \pm 0.6$\,$\mu$m for Gd5\% to $0.9 \pm 0.5$\,$\mu$m, $1.3 \pm 0.7$\,$\mu$m, and $1.5 \pm 0.6$\,$\mu$m for Gd10\%, Gd15\%, and Gd20\%, respectively. Overall, the particle size distribution and mean grain sizes indicate a systematic increase in grain size with increasing Gd substitution.

\subsection{EDS analysis}

\begin{figure}
\centering
\includegraphics[scale=0.7]{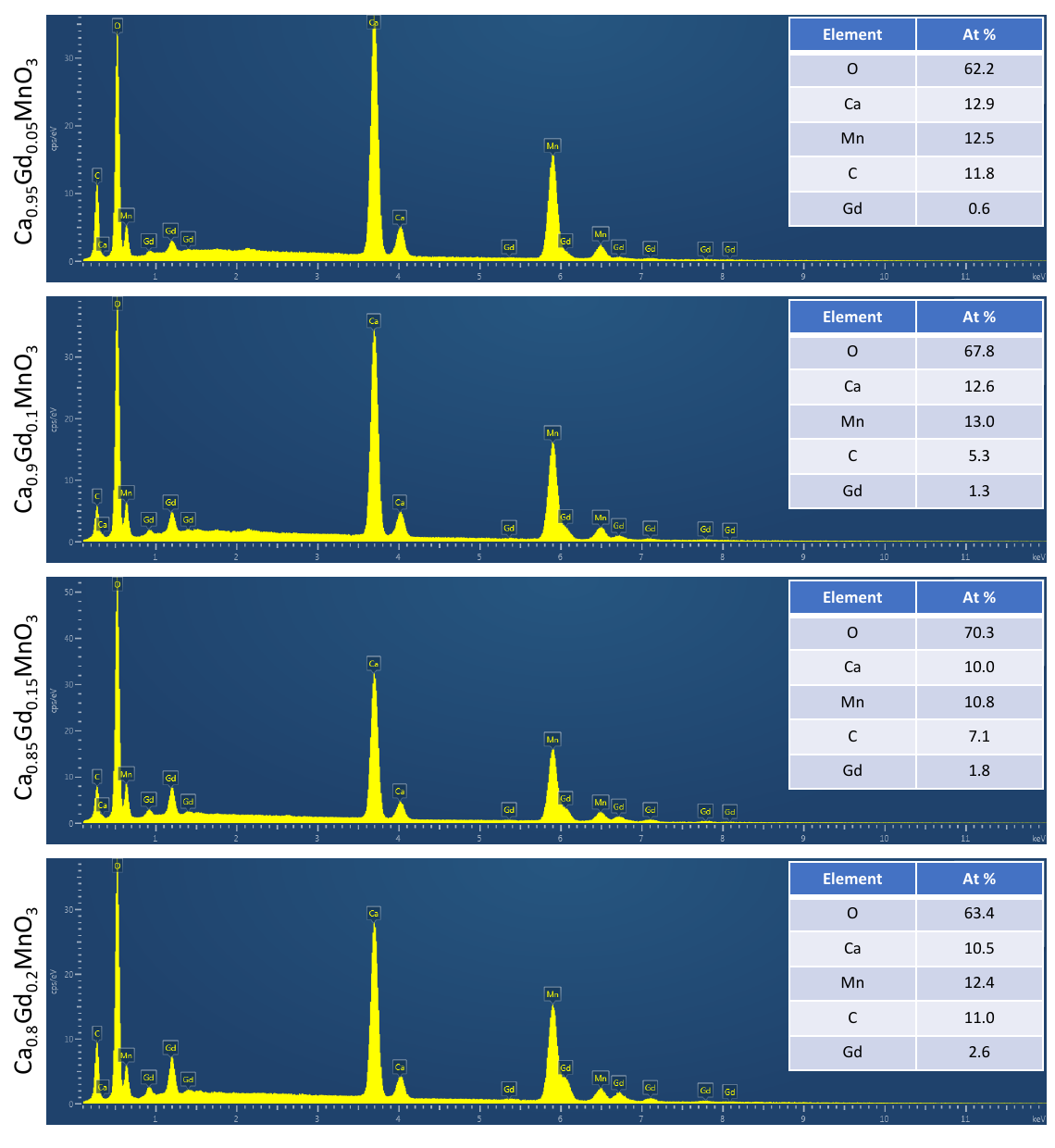}
\caption{EDS analysis of the spectra Ca$_{1-x}$Gd$_x$MnO$_3$ ($x = 0.05$, 0.1, 0.15, and 0.2).}
\label{fig:supplement_EDS}
\end{figure}

EDS measurements were performed at a working distance (WD) of 10\,mm and an accelerating voltage of 15\,kV. At this accelerating voltage, the electron beam interaction volume extends approximately 1–3\,$\mu$m into the sample, depending on the material and local composition. The EDS analysis of the spectra Ca$_{1-x}$Gd$_x$MnO$_3$ ($x = 0.05$, 0.1, 0.15, and 0.2) is shown in Fig.\ \ref{fig:supplement_EDS}.

For each sample, EDS analysis was performed at ten different locations. The elemental concentrations reported in Table \ref{tab:wt_percentage} (Table \ref{tab:at_percentage}) represent the mean wt.\% (at.\%) values obtained from the ten measurements, with the corresponding standard deviations indicating the variation among the measured values. The mean Ca and Gd concentrations were used to calculate the Gd substitution parameter, ($x$), Ca$_{1-x}$Gd$_x$MnO$_3$.

\begin{table}
\footnotesize
\centering
\setlength{\tabcolsep}{5pt}
\begin{tabular}{|l|cccccccc|}
\hline
Sample/wt.\% & O & Mn & Ca & C & Gd & Si & Au & Al \\ \hline
Gd5\% & $40.5 \pm 0.4$ & $28.3 \pm 0.3$ & $21.7 \pm 0.6$ & $5.4 \pm 0.5$ & $4.2 \pm 0.1$ & & & \\
Gd10\% & $40 \pm 1$ & $26 \pm 2$ & $18.5 \pm 0.8$ & $3.8 \pm 0.9$ & $7.3 \pm 0.4$ & $0.9 \pm 0.7$ & $4 \pm 2$ & $0.7 \pm 0.3$ \\ 
Gd15\% & $43 \pm 5$ & $25 \pm 3$ & $17 \pm 2$ & $4 \pm 1$ & $12 \pm 1$ & & & \\
Gd20\% & $37.9 \pm 0.7$ & $25.7 \pm 0.3$ & $15.7 \pm 0.3$ & $4.8 \pm 0.9$ & $15.9 \pm 0.4$ & & & \\ 
\hline
\end{tabular}
\caption{Mean elemental concentrations and corresponding standard deviations obtained from ten EDS measurements performed at different locations on each of the four samples. The concentrations are reported in wt.\%. 
\label{tab:wt_percentage}}
\end{table}

\begin{table}
\footnotesize
\centering
\setlength{\tabcolsep}{5pt}
\begin{tabular}{|l|cccccccc|}
\hline
Sample/at.\% & O & Mn & Ca & C & Gd & Si & Au & Al \\ \hline
Gd5\% & $62.3 \pm 0.5$ & $12.7 \pm 0.3$ & $13.3 \pm 0.5$ & $11 \pm 1$ & $0.70 \pm 0.05$ & & & \\
Gd10\% & $65 \pm 2$ & $12.1 \pm 0.8$ & $11.9 \pm 0.5$ & $8 \pm 2$ & $1.20 \pm 0.09$ & $0.7 \pm 0.6$ & $0.5 \pm 0.3$ & $0.7 \pm 0.3$ \\ 
Gd15\% & $68 \pm 4$ & $12 \pm 2$ & $11 \pm 2$ & $4 \pm 1$ & $1.9 \pm 0.4$ & & & \\
Gd20\% & $64 \pm 2$ & $12.5 \pm 0.3$ & $10.5 \pm 0.3$ & $11 \pm 2$ & $2.70 \pm 0.09$ & & & \\ 
\hline
\end{tabular}
\caption{Mean elemental concentrations, Gd substitution, and corresponding standard deviations obtained from ten EDS measurements performed at different locations on each of the four samples. The concentrations are reported in at.\%. 
\label{tab:at_percentage}}
\end{table} 

The EDS results obtained for our Ca$_{1-x}$Gd$x$MnO3 samples are consistent with those reported for other samples from the same batch \cite{rosic_effects_2015}. As we can see, the measured Ca and Gd concentrations are consistent with the Mn content, with Ca + Gd being approximately equal to Mn, as expected for the Ca$_{1-x}$Gd$_x$MnO$_3$ stoichiometry. The oxygen content determined by EDS (62–68 at.\%) is somewhat higher than the nominal stoichiometric value of 60 at.\%. However, this deviation should be interpreted with caution, as quantitative determination of light elements such as oxygen by EDS is more susceptible to absorption and surface effects. Therefore, the higher measured oxygen content should not be directly interpreted as evidence of oxygen excess in the crystal structure.

In contrast, the Ca/Gd ratios provide a more robust indication of the cation composition, yielding calculated Gd substitution parameters of $x = 0.050$, 0.092, 0.147, and 0.205 for the Gd5\%, Gd10\%, Gd15\%, and Gd20\% samples, respectively, in good agreement with the nominal substitution levels. This confirms that Gd is well incorporated in the Ca$_{1-x}$Gd$_x$MnO$_3$ structure with no evidence of significant Gd loss or disruption of the Ca/Gd substitution trend. 

As we can see, the EDS spectra of all our samples, besides the expected signals coming from the constitutive elements: Ca, Gd, Mn, and O, contain an additional signal coming from carbon. In the EDS spectra reported in Ref.\ \cite{rosic_effects_2015}, a C signal was also present, although carbon was not included in the previously reported quantitative elemental composition. In the present analysis, the C signal was clearly detected and consequently included in the quantitative EDS results. The presence of carbon may be related to the sample mounting medium and/or surface contamination, and its contribution should therefore be considered when comparing the absolute elemental concentrations, particularly the oxygen content.

Finally, the EDS spectrum of the Ca$_{1-x}$Gd$x$MnO3 sample with $x = 0.10$ contains small additional signals coming from Si, Au, and Al. Such minor signals are not unusual for EDS and might originate from the sample holder and/or surface contamination. 

\subsection{Determination of the Gd content}

The Gd substitution parameter $x$ in the Ca$_{1-x}$Gd$_x$MnO$_3$ composition was estimated from the Ca and Gd contents obtained by EDS analysis. For the EDS results reported in at.\%, the Gd substitution parameter, $x$, was calculated directly from the Ca and Gd concentrations according to $x = C_\mathrm{Gd}/(C_\mathrm{Ca} + C_\mathrm{Gd})$, where $C_\mathrm{Ca}$  and $C_\mathrm{Gd}$ are the corresponding atomic percentages obtained from EDS analysis.

\begin{table}
\centering
\setlength{\tabcolsep}{5pt}
\begin{tabular}{|l|cccc|}
\hline
Sample & Ca (at.\%) & Gd (at.\%) & Calculated $x$ & Estimated composition \\ \hline
Gd5\% & 13.3 & 0.7 & 0.050 & Ca$_{0.95}$Gd$_{0.05}$MnO$_3$ \\
Gd10\% & 11.9 & 1.2 & 0.092 & Ca$_{0.908}$Gd$_{0.092}$MnO$_3$ \\ 
Gd15\% & 11 & 1.9 & 0.147 & Ca$_{0.853}$Gd$_{0.147}$MnO$_3$ \\
Gd20\% & 10.5 & 2.7 & 0.205 & Ca$_{0.795}$Gd$_{0.205}$MnO$_3$ \\ 
\hline
\end{tabular}
\caption{EDS-derived Ca and Gd contents and estimated compositions of Ca$_{1-x}$Gd$_x$MnO$_3$ samples. 
\label{tab:composition}}
\end{table}

The calculated values of $x$ are in good agreement with the nominal Gd substitution of the investigated samples, namely approximately 0.05, 0.10, 0.15, and 0.20 (Table \ref{tab:composition}). The results therefore indicate an increasing Gd content with increasing nominal Gd substitution.

\section{Width of the charge order transition}

\begin{figure}
\centering
\includegraphics[scale=0.45]{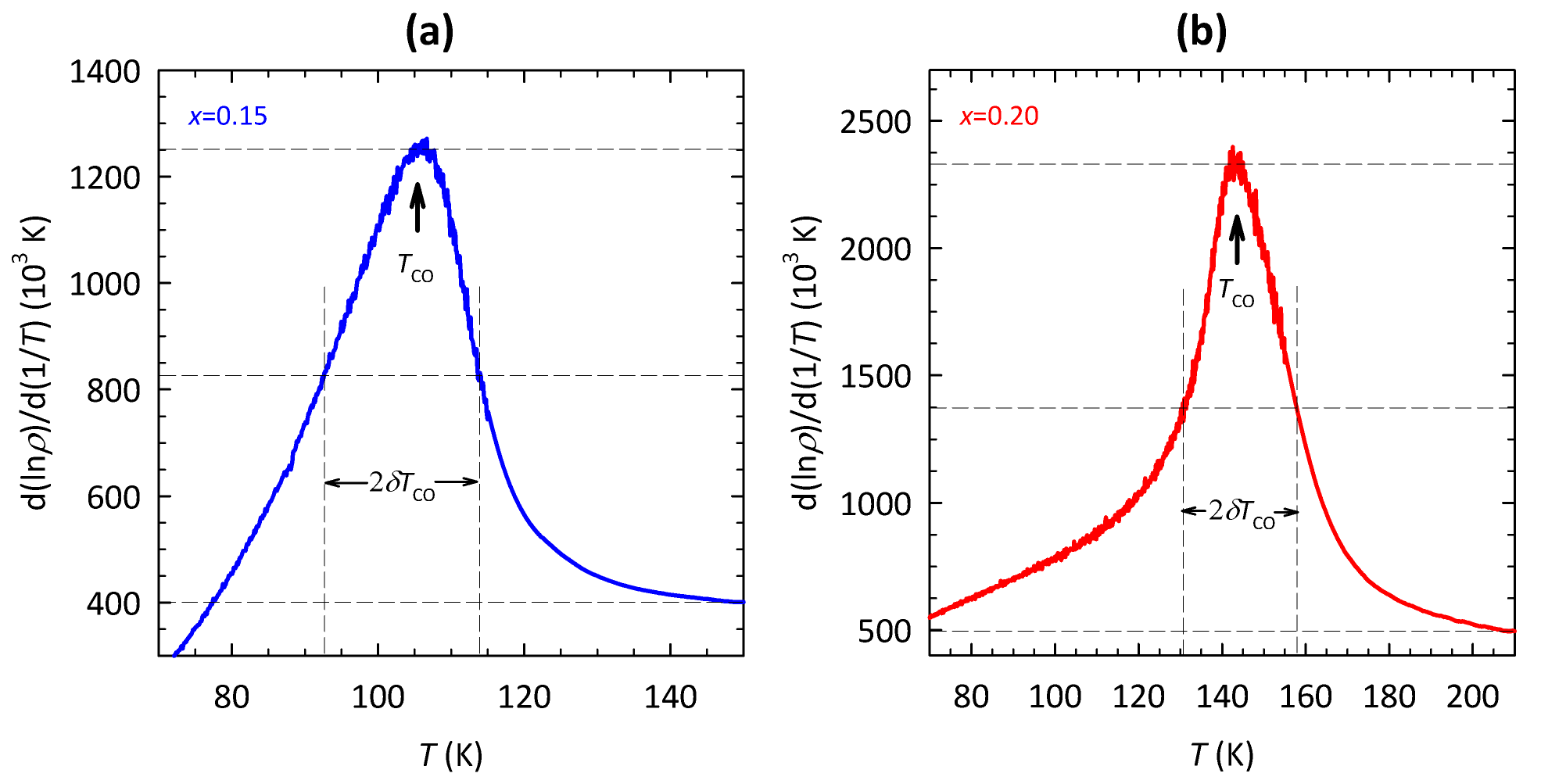}
\caption{The maximum in the logarithmic resistivity derivative $\mathrm{d}\ln\rho/\mathrm{d}(1/T)$ for Ca$_{1-x}$Gd$_x$MnO$_3$ with \textbf{(a)} $x = 0.15$ and \textbf{(b)} $x = 0.20$. The full width at half maximum $2\delta T_\mathrm{CO}$ is around 20\,K and 30\,K for $x = 0.15$ and 0.20, respectively which gives $2\delta T_\mathrm{CO}/T_\mathrm{CO}$ around 20\,\% for both samples.}
\label{fig:supplement_CO_width}
\end{figure}

As shown in Fig.\ 2 of the main manuscript, the logarithmic resistivity derivative $\mathrm{d}\ln\rho/\mathrm{d}(1/T)$ for the Ca$_{1-x}$Gd$_x$MnO$_3$ samples with $x = 0.15$ and 0.20 exhibits a maximum at $T_\mathrm{CO} \approx 100$\,K and 150\,K, respectively, which is a clear fingerprint of a charge order (CO) transition in manganites \cite{DAGOTTO2001}. The observed CO transition is quite broad since $2\delta T_\mathrm{CO}/T_\mathrm{CO}$ is around 20\,\% for both samples (Fig.\  \ref{fig:supplement_CO_width}), where $2\delta T_\mathrm{CO}$ is the full width at half maximum \cite{vuletic_spin-ladder_2006}. Such a broad transition implies that the CO develops only at short range due to a significant level of disorder, which is in line with the Mott-Anderson localization picture  \cite{parzer_mapping_2025,marie_real-space_2022,di_sante_disorder-driven_2017,terletska_fingerprints_2011,dobrosavljevic_typical-medium_2010,aguiar_critical_2009,shinaoka_single-particle_2009,byczuk_mott-hubbard_2005} discussed in the main manuscript. 

\section{Curie-Weiss fitting parameters}

As shown in Fig.\ 3 of the main manuscript, magnetic dc susceptibility $\chi_{\mathrm{dc}}$ of Ca$_{1-x}$Gd$_x$MnO$_3$ at high-$T$ shows simple paramagnetic behavior that can be well fitted to the conventional Curie-Weiss law $\chi = C/(T-\mathrm{\Theta})$. Here, the constant $C$ is a measure of the effective magnetic moment of paramagnetic spins and the Curie-Weiss temperature $\Theta$ is a measure of the effective magnetic interaction between the spins. The values of the fitting parameters are given in Table \ref{tab:Curie-Weiss_parameters}. 

As we can see, the experimentally determined effective magnetic moment is in excellent agreement with the calculated value based on the sample stoichiometry. The Curie-Weiss temperature changes sign between $x = 0.05$ and 0.10 from negative to positive and for $x \geq 0.10$ $\Theta$ increases with increasing $x$. On the other hand, the corresponding magnetic transition temperature stays practically intact with increasing $x$ (Fig.\ 3 of the main manuscript). This implies that the effective magnetic interaction is a result of two opposite interactions of comparable strength, the fraction of which changes with $x$. Taking into account the well-known mixed valence state in manganites Mn$^{3+}$\,-\,Mn$^{4+}$ \cite{DAGOTTO2001}, such behavior is in line with increasing number of Mn$^{3+}$ induced by Gd-doping which leads to increasing number of Mn$^{3+}$\,-\,Mn$^{4+}$ pairs that interact predominantly via FM double exchange, in contrast to Mn$^{3+}$\,-\,Mn$^{3+}$ and Mn$^{4+}$\,-\,Mn$^{4+}$ pairs which interact predominantly via AFM superexchange.

\begin{table}
\centering
\setlength{\tabcolsep}{22pt}
\begin{tabular}{|l|ccccc|}
\hline
Gd-doping ($x)$ & 0 & 0.05 & 0.10 & 0.15 & 0.20 \\ \hline
$\Theta$/K (experimental) & -500 & -58.5 & 16.1 & 86.5 & 106.9 \\
$p_\mathrm{eff}$ (experimental) & - & 4.31 & 4.80 & 4.90 & 5.48 \\
$p_\mathrm{eff}$ (calculated) & 3.87 & 4.31 & 4.71 & 5.08 & 5.42 \\ 
\hline
\end{tabular}
\caption{Curie-Weiss fitting parameters for the Ca$_{1-x}$Gd$_x$MnO$_3$ samples as a function of $x$. The Curie-Weiss temperature $\Theta$ and the effective magnetic moment $p_\mathrm{eff}$ are extracted from the Curie-Weiss fits $\chi = C/(T-\mathrm{\Theta})$ shown in Fig.\ 3 of the main manuscript. The values of $p_\mathrm{eff}$ are calculated from $C = N p_\mathrm{eff}^2 \mu_B^2/3 k_B$, where $N$ is the total number of Mn$^{4+}$, Mn$^{3+}$, and Gd$^{3+}$ moments, $\mu_B$ is the Bohr magneton, and $k_B$ is the Boltzmann constant. For comparison, also given is $p_\mathrm{eff}$ calculated from stoichiometry for independent Mn$^{4+}$, Mn$^{3+}$, and Gd$^{3+}$ moments: $(p_\mathrm{eff})^2 = (1-x) \cdot [p_\mathrm{eff}(\mathrm{Mn}^{4+})]^2 + x\cdot [p_\mathrm{eff}(\mathrm{Mn}^{3+})]^2 + x \cdot [p_\mathrm{eff}(\mathrm{Gd}^{3+})]^2$ \cite{kittel_introduction_1996}. The Curie-Weiss temperature for the parent compound CaMnO$_3$ is taken from Ref.\ \cite{briatico_double-exchange_1996}. 
\label{tab:Curie-Weiss_parameters}}
\end{table}

\section{Magnetization saturation values}

As shown in Fig.\ 4 of the main manuscript, the $M$-$H$ curves of Ca$_{1-x}$Gd$_x$MnO$_3$ saturate at values that are significantly smaller than the full FM saturation expected from stoichiometry. The comparison between the measured and the calculated magnetization saturation values are given in Table \ref{tab:saturation_parameters}. This comparison enables us to get a crude estimate of the fraction of FM clusters $f_\mathrm{FM}$ in the Ca$_{1-x}$Gd$_x$MnO$_3$ samples. If there were no magnetic moments associated with Gd dopands, it would be enough to take the ratio of the measured and the calculated saturation value. Here however, we have to subtract the contribution of Gd dopands, which we assume to behave as almost free paramagnetic spins and are therefore completely aligned with the field at $T = 2$\,K and $H = 70$\,kOe \cite{kittel_introduction_1996} (Table \ref{tab:saturation_parameters}). 

\begin{table}
\centering
\setlength{\tabcolsep}{20pt}
\begin{tabular}{|l|ccccc|}
\hline
Gd-doping ($x$) & 0 & 0.05 & 0.10 & 0.15 & 0.20 \\ \hline
$M_{sat}$/$\mu_B$ [experimental] & - & 0.92 & 1.67 & 1.32 & 1.55 \\
$M_{sat}$/$\mu_B$ [calculated] & 3 & 3.05 & 3.1 & 3.15 & 3.2 \\
$M_{sat}$(Gd$^{3+}$)/$\mu_B$ [calculated] & 0 & 0.35 & 0.7 & 1.05 & 1.4 \\
$f_\mathrm{FM}$ (\%) & - & 18.7 & 31.3 & 8.6 & 4.7 \\
\hline
\end{tabular}
\caption{Magnetization saturation values for the Ca$_{1-x}$Gd$_x$MnO$_3$ samples as a function of $x$. The saturation values $M_{sat}$ are extracted from $M-H$ curves in Fig.\ 4 of the main manuscript. For comparison, also given are the theoretical saturation values $M_{sat}$ calculated from stoichiometry, for the case in which the whole sample is FM: $M_{sat} = (1-x) \cdot M_{sat}(\mathrm{Mn}^{4+}) + x \cdot M_{sat}(\mathrm{Mn}^{3+})$ \cite{kittel_introduction_1996}. A crude estimate of the fraction of FM clusters is obtained from the expression: $f_\mathrm{FM} = \left(M_{sat}\mathrm{[experimental]} - M_{sat}(\mathrm{Gd}^{3+})\mathrm{[calculated]}\right)/M_{sat}\mathrm{[calculated]}$, where $M_{sat}(\mathrm{Gd}^{3+})\mathrm{[calculated]}$ represents the theoretical contribution of only Gd$^{3+}$ dopands (see text).  
\label{tab:saturation_parameters}}
\end{table}

As we can see, the fraction of FM clusters increases with increasing $x$, reaches a maximum value for $x = 0.10$, then decreases with further increasing $x$, and becomes almost negligible for $x = 0.20$. Such behavior implies that the AFM nature first becomes weaker with Gd-doping and then gets stronger with further doping. This is in sharp contrast with the Curie-Weiss temperature in Table \ref{tab:Curie-Weiss_parameters} which implies a monotonous increase of the FM-like character of the effective interaction with $x$. We therefore conclude that the AFM nature for $x > 0.10$ is not driven by the magnetic interaction, but the CO interaction that is responsible also for the pronounced insulating behavior for $x \geq 0.15$ shown in Fig.\ 2 of the main manuscript.

\section{Decomposition of the dc resistivity}

\begin{figure}
\centering
\includegraphics[scale=0.45]{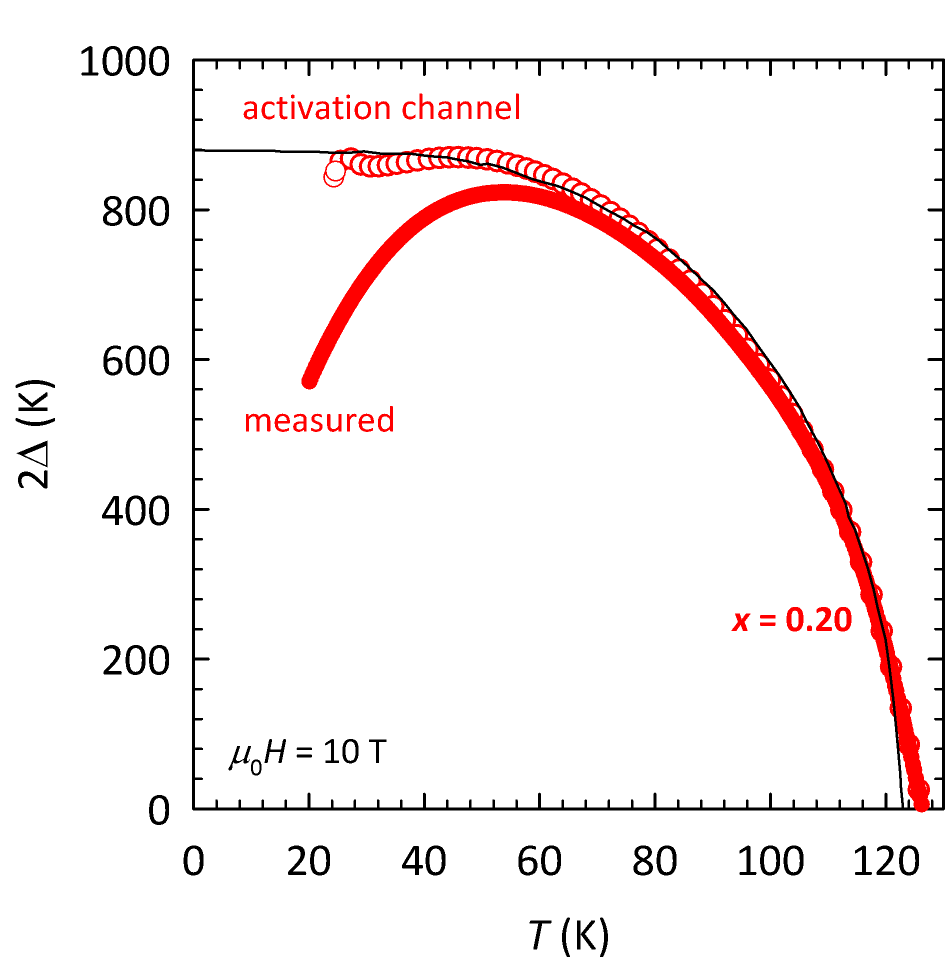}
\caption{The $T$-dependence of the extracted energy gap directly from the measured data (full red symbols) and from the activation channel (empty red symbols) depicted in Fig.\ 6 of the main manuscript. Black line represents the fit of the theoretical mean-field curve to our data \cite{Tinkham_book}.}
\label{fig:supplement_resistivity_decomposition}
\end{figure}

As evident from Fig.\ 6 of the main manuscript, the measured resistivity in the CO/AFM phase of the Ca$_{1-x}$Gd$_x$MnO$_3$ sample with $x = 0.20$ does not follow simple activated transport $\rho(T) = \rho_0 \exp(\Delta/T)$ related to the CO energy gap $2\Delta$ expected from theory \cite{phan_metallic_2016}. A careful analysis shows that, in fact, none of the known insulating mechanisms are able to describe the measured $\rho(T)$ curve at low-$T$ for $x = 0.20$. We therefore consider activated transport with a general, $T$-dependent gap $\rho(T) = \rho_0 \exp(\Delta(T)/T)$. If the constant $\rho_0$ is set in such a way that $2\Delta(T)$ vanishes at the CO transition temperature $T_\mathrm{CO}$, we find that the extracted gap nicely follows the mean-field-like behavior down to about 50\,K, below which it displays a decrease on cooling that is inconsistent with the assumed
mean-field gap dependence (Fig.\ \ref{fig:supplement_resistivity_decomposition}).

The apparent non-physical behavior of $2\Delta(T)$ can be escaped if we assume an additional conduction channel that at low-$T$ shorts out the main activation channel. The additional channel is assumed to follow some form of hopping conduction mechanism, which can be described by a generic form $\rho \propto \exp(T_0/T)^{\alpha}$, where $T_0$ and $\alpha$ are constants. The remaining activation channel is then calculated by assuming a simple parallel resistor model: $1/\rho_\mathrm{measured} = 1/\rho_\mathrm{VRH} + 1/\rho_\mathrm{activation}$ (Fig.\ 6 of the main manuscript). We have considered several different hopping mechanisms: i) the nearest-neighbor hopping, for which $\alpha = 1$; ii) the Mott one-dimensional variable range hopping (VRH), certain granular hopping models, and Efros-Shklovskii VRH, all of which can be described with $\alpha = 1/2$; iii) the Mott two-dimensional VRH, for which $\alpha = 1/3$; and (iv) the Mott three-dimensional (3D) VRH, for which $\alpha = 1/4$. The best overall fit was obtained for $\alpha=1/4$, corresponding to Mott 3D VRH $\rho_\mathrm{VRH} \propto \exp(T_0/T)^{1/4}$, where $T_0$ represents a characteristic VRH activation energy \cite{Mott_Book}. The Mott 3D VRH mechanism is highly plausible given the 3D nature of Ca$_{1-x}$Gd$_x$MnO$_3$ and has been previously reported in several closely related manganites: La$_{1-x}$Ca$_x$MnO$_3$ \cite{tafra_colossal_2025}, Nd$_{0.52}$Sr$_{0.48}$MnO$_3$ \cite{wagner_spin_1998}, La$_{1-x}$Ba$_x$MnO$_3$ \cite{laiho_mechanisms_2005}, and La$_{1-x}$Sr$_x$Mn$_{1-y}$Fe$_{y}$O$_{3}$ \cite{zakhvalinskii_variable-range_2011}. Such two-conduction-channel analysis enables us to calculate $\rho_\mathrm{activation}$, from which we extract the CO energy gap $2\Delta(T)$ that follows the mean-field-like curve over a substantially broader temperature range than the activation scale extracted directly from the measured resistivity (Fig.\ \ref{fig:supplement_resistivity_decomposition}). For the mean-field fits, we use the normalized temperature dependence of the BCS order parameter \cite{Tinkham_book},
\begin{equation}
    2\Delta(T)=2\Delta(0)b(t), \qquad t=T/T_{\mathrm{CO}},
\end{equation}
where $b(t)$ is the positive solution for $0<t<1$ of the normalized weak-coupling BCS gap equation
\begin{equation}
    \int_0^\infty
    \left[
    \frac{\tanh\left(\frac{a\sqrt{u^2+b^2}}{2t}\right)}
         {\sqrt{u^2+b^2}}
    -\frac{1}{\sqrt{u^2+1}}
    \right]du=0,
\end{equation}
with $a=\pi e^{-\gamma_{\mathrm E}}\simeq1.764$,
where $\gamma_{\mathrm E}$ is the Euler--Mascheroni constant, and $b(0)=1$, $b(1)=0$. Only the normalized temperature dependence is taken from BCS theory; $2\Delta(0)$ and $T_{\mathrm{CO}}$ are independent fitting parameters.

The same analysis can be performed for $\rho(T)$ curves at all magnetic fields. The corresponding fitting parameters as a function of magnetic field are given in Table \ref{tab:BCS_analysis}. As we can see, $2\Delta(0)$ and $T_\mathrm{CO}$ both decrease with increasing field, but their ratio $2\Delta(0)/T_\mathrm{CO}$ remains practically constant. The value $2\Delta(0)/T_\mathrm{CO} \approx 7$ however, is far from the weak-coupling BCS value $2\Delta(0)/T_c\simeq3.52$, used here as a mean-field benchmark \cite{Tinkham_book}. Similarly high value of $2\Delta(0)/T_c$ has been recently observed in the organic conductor $\alpha$-(BEDT-TTF)$_2$I$_3$ \cite{ivek_semimetallic_2017} and ascribed to strong fluctuations of the underlying order parameter. Indeed, according to Kupčić et al.\ \cite{kupcic_cdw_2014}, fluctuations have little influence on the low-temperature value of the theoretical order parameter
$2\Delta(0)$, but substantially lower the critical temperature and
thus strongly affect the $2\Delta(0)/T_c$ ratio. 

\begin{table}
\small
\centering
\setlength{\tabcolsep}{11pt}
\begin{tabular}{|l|cccccc|}
\hline
$\mu_0 H$ (T) & 0 & 5 & 8 & 10 & 12 & 16 \\ \hline
$T_\mathrm{CO}$ (K) & $147 \pm 7$ & $140 \pm 7$ & $133 \pm 7$ & $123 \pm 6$ & $116 \pm 6$ & $103 \pm 5$ \\
$2\Delta(0)$ (K) & $1020 \pm 50$ & $1000 \pm 50$ & $940 \pm 50$ & $880 \pm 40$ & $838 \pm 40$ & $790 \pm 40$ \\
$2\Delta(0)/T_\mathrm{CO}$ & $6.9 \pm 0.3$ & $7.1 \pm 0.3$ & $7.1 \pm 0.3$ & $7.2 \pm 0.3$ & $7.2 \pm 0.3$ & $7.7 \pm 0.3$ \\
$T_0$ ($10^6$ K) & $9.8 \pm 0.2$ & $9.2 \pm 0.2$ & $8.8 \pm 0.2$ & $8.0 \pm 0.2$ & $7.5 \pm 0.2$ & $5.6 \pm 0.1$ \\
\hline
\end{tabular}
\caption{Magnetic field dependence of the fitting parameters of dc resistivity for the Ca$_{1-x}$Gd$_x$MnO$_3$ sample $x = 0.20$ determined from the procedure shown in Fig.\ 6 of the main manuscript. The first row gives the CO transition temperature $T_\mathrm{CO}$ and the zero-temperature CO energy gap $2\Delta(0)$ extracted from the mean-field fits shown in Fig. 6(b) of the main manuscript. The third row gives the corresponding $2\Delta(0)/T_\mathrm{CO}$ ratio. The fourth row gives the values of the VRH activation energy $T_0$ extracted from the VRH fit shown in Fig.\ 6(a) of the main manuscript.}
\label{tab:BCS_analysis}
\end{table}

Furthermore, the VRH activation energy $T_0$ decreases with magnetic field (Table \ref{tab:BCS_analysis}), which is a clear fingerprint of the so-called spin-dependent VRH, in which electron localization is induced by spin, rather than structural disorder \cite{viret_magnetic_1997}. The presence of the spin disorder is corroborated by the observed cluster spin-glass like transition, discussed in the main text. Similar spin-dependent 3D VRH has been previously reported in several closely related manganites: La$_{1-x}$Ca$_x$MnO$_3$ \cite{tafra_colossal_2025}, Nd$_{0.52}$Sr$_{0.48}$MnO$_3$ \cite{wagner_spin_1998}, La$_{1-x}$Ba$_x$MnO$_3$ \cite{laiho_mechanisms_2005}, and La$_{1-x}$Sr$_x$Mn$_{1-y}$Fe$_{y}$O$_{3}$ \cite{zakhvalinskii_variable-range_2011}.

\end{document}